# Resolving Finite-Temperature Quantum Transport via Physics-Constrained Generative Modeling

Yinge Niu[1], Weishen Li[1], Xintian Liu[1], Xinyue Zou[1], Xinying Sun[1], Ziyan Kou[1], Xilong Xu[1], Ruge Quhe[1,*]

[1] State Key Laboratory of Information Photonics and Optical Communications, School of Physical Science and Technology, Beijing University of Posts and Telecommunications, Beijing 100876, China

[*]E-mail: quheruge@bupt.edu.cn

## Abstract

Thermal atomic fluctuations substantially modify quantum transport in nanoscale devices, yet conventional molecular dynamics (MD) coupled with nonequilibrium Green’s-function (NEGF) calculations remains computationally prohibitive at scale. Here we present a physics-constrained generation–prediction framework for finite-temperature transport simulations in two-terminal nanoscale devices and demonstrate its performance on graphene. Normal-mode coefficient flow (NM-Flow) generates thermal atomic configurations at a prescribed channel length, and a boundary-aware (BA) predictor evaluates their transport properties within a coupled NM–BA cascade. Once trained, NM-Flow reproduces MD reference distributions of atomic displacements and carbon–carbon (C–C) bond lengths on held-out conditions while sampling configurations over five orders of magnitude faster than MD. The BA predictor matches leading graph neural networks in accuracy across the full transmission spectrum and improves agreement between predicted and reference spectral fluctuations by over 60% relative to baselines. In a large-scale sampling test across 50,000 generated configurations, NM–BA identifies both high- and low-conductance states beyond the range observed in 500 MD snapshots. NEGF calculations confirm these extreme states and associate their conductance contrast with spatial variations in C–C bond strain within individual configurations. This framework thus provides an efficient route for large-scale finite-temperature transport simulations, enabling distribution-level prediction and variability-aware assessment of two-dimensional devices.

# I Introduction

Predicting electronic transport under realistic operating temperatures is a fundamental challenge in condensed matter physics, materials science, and nanoelectronics. As two-dimensional channels scale toward the atomic limit, thermal lattice vibrations couple directly to electronic states, scattering charge carriers and setting intrinsic limits on mobility.[1,2] Momentum-space perturbation theory resolves phonon-limited transport in periodic crystals,[1] whereas real-space density-functional theory (DFT) combined with nonequilibrium Green’s functions (NEGF) treats open-boundary device geometries directly.[3,4] Paired with special thermal displacement schemes[5] or molecular dynamics (MD) snapshots,[6,7] this real-space approach captures how flexural bending and local bond distortions in graphene perturb orbital overlap[8] [Fig. 1(a)]. These thermal deformations suppress coherent transmission and reduce conductance with increasing temperature [Fig. 1(b,c)]. Resolving ensemble statistics and rare transport tails demands repeated self-consistent calculations across large configurational sets, and machine-learned electronic surrogates[9,10] still depend on expensive MD trajectories. Finite-cutoff graph models with global pooling also smooth away the axial and boundary correlations needed to resolve configuration-specific conductance fluctuations.

Deep generative modeling provides an efficient strategy for learning high-dimensional structural distributions and accelerating configurational sampling across materials systems. Diffusion models and flow-matching frameworks have advanced 3D structure generation of proteins and inorganic crystals, including Chroma,[11] CDVAE,[12] DiffCSP,[13] MatterGen,[14] FlowMM,[15] and CrystalFlow.[16] Embedding geometric symmetries and physical constraints improves structural validity and data efficiency,[17] while flow-based formulations require far fewer integration steps than iterative diffusion.[15,16] To accelerate atomistic sampling, Boltzmann generators[18] map simple priors to equilibrium many-body distributions via invertible transformations, whereas LiFlow[19] learns conditional atomic-displacement distributions to speed up MD in crystalline solids. Recent studies further show that conditioning generative models on target properties allows direct generation of crystals with desired physical characteristics.[14,16,20] Extending generative sampling to open-boundary two-terminal devices introduces distinct physical constraints that are absent in periodic bulk crystals or isolated molecules. Thermal vibrations must remain confined to the active channel while semi-infinite electrodes preserve exact equilibrium periodicity, yet unconstrained atom-resolved models struggle to balance smooth boundary decay with stiff covalent bonds.

In this study, we present a physics-constrained generation–prediction framework for finite-temperature quantum transport in two-terminal graphene devices. A normal-mode coefficient flow (NM-Flow) addresses the open-boundary sampling bottleneck by expanding channel lattice displacements in an analytic clamped-beam basis that confines thermal motion and preserves equilibrium electrode boundaries by construction. To resolve nonlocal configuration-dependent transport, a boundary-aware (BA) PaiNN[21] predictor combines local equivariant atomic environments with ordered axial and electrode tokens, energy-queried cross-attention, and an exact 0 K displacement gate. Following staged structural pretraining, ensemble spectral adaptation, and restricted joint refinement, we evaluate both modules across unseen lattice temperatures and channel lengths against representative generative and graph neural baselines. Coupling rapid modal generation with fluctuation-resolved spectral prediction in the NM–BA cascade enables statistical exploration of rare conductance tails, where independent DFT–NEGF validation links macroscopic transport suppression directly to its microscopic structural origin.

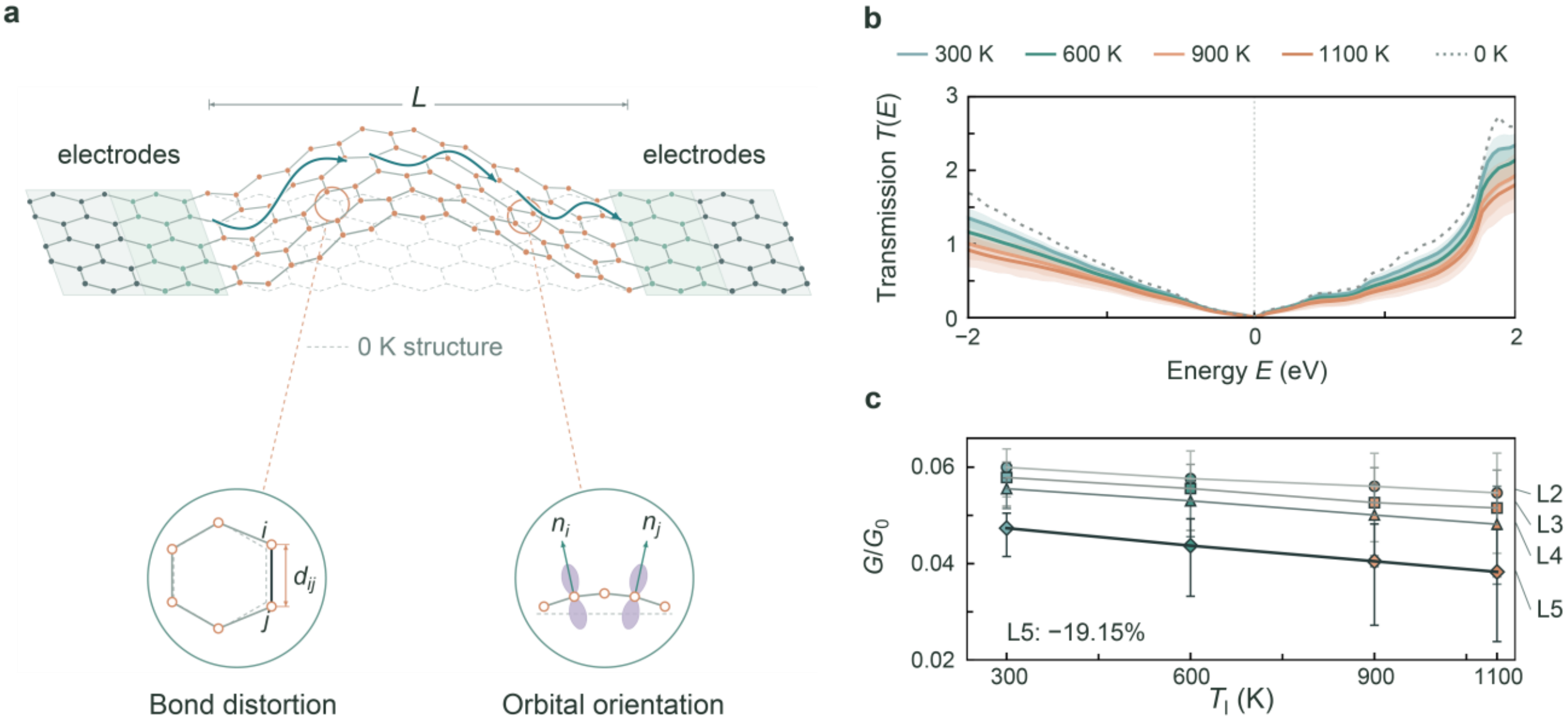

**Figure 1.** Thermal geometry and electronic transport in two-terminal graphene channels. (a) Representative thermal configuration of a channel of length $L$ overlaid on the dashed 0 K structure between equilibrium electrodes, illustrating local bond distortion ($d_{ij}$) and orbital orientation ($\mathbf{n}_i$, $\mathbf{n}_j$). (b) Mean transmission spectra $T(E)$ and 5th–95th percentile bands for the longest channel L5 at four lattice temperatures alongside the 0 K reference spectrum. (c) Mean linear-response conductance $G/G_0$ and 5th–95th percentile whiskers versus lattice temperature $T_l$ for devices L2–L5 of increasing channel length at $T_{\mathrm{e}} = 300$ K and $\mu = 0$ eV, showing a 19.15% decrease for L5 between 300 and 1100 K. Full geometric parameters for devices L1–L5 are listed in the Supplementary Materials (Table S1).

# II Methods

## A Reference MD–NEGF data

Five two-terminal graphene devices (L1–L5) were modeled as finite channels connected to two semi-infinite graphene electrodes, with channel lengths ranging from 11.1 to 40.6 Å. Consistent with open-boundary NEGF transport modeling, thermal lattice vibrations during MD were confined to the central channel while electrode atoms remained at their equilibrium positions to preserve semi-infinite electrode periodicity [Fig. 2(a)]. Classical MD in the canonical (NVT) ensemble was run with the Tersoff potential[22] and a Langevin thermostat.[23] Configurations were sampled at nine lattice temperatures from 200 to 1100 K in 100 K increments, excluding 400 K. For each device–temperature condition, 500 runs were initialized from the 0 K structure with Maxwell–Boltzmann velocities independently sampled at the target temperature. Each run used a 1 fs time step and lasted 10 ps, and its final configuration was retained for the transport calculation.

Zero-bias transmission of each sampled configuration was calculated with density-functional theory (DFT) combined with the NEGF method[3,4] while holding the atomic coordinates fixed. Electronic structure calculations employed the Perdew–Burke–Ernzerhof (PBE) exchange–correlation functional,[24] PseudoDojo norm-conserving pseudopotentials,[25] and the corresponding Medium numerical atomic-orbital basis sets. Self-consistent runs used a 55 Hartree density-mesh cutoff, a $1 \times 7 \times 51$ Monkhorst–Pack grid[26] for the electrodes, and Fermi–Dirac occupations at 300 K. The retarded Green’s function is

$$G^r(E) = [(E + i0^+)S - H - \Sigma_L^r - \Sigma_R^r]^{-1}, \tag{1}$$

where $H$ and $S$ are the Hamiltonian and overlap matrices, and $\Sigma_L^r$ and $\Sigma_R^r$ are the retarded self-energies of the left and right electrodes, respectively. $E$ is referenced to the average electrode Fermi level. The coherent elastic transmission of configuration $R_i$ is

$$T_i(E) = \mathrm{Tr}[\Gamma_L G^r \Gamma_R G^a]. \tag{2}$$

Here, $\Gamma_\alpha = i(\Sigma_\alpha^r - \Sigma_\alpha^a)$ is the broadening matrix of electrode $\alpha = L$ or $R$, $G^a = (G^r)^\dagger$ is the advanced Green’s function, and $\mathrm{Tr}$ denotes the trace. Spectra were calculated on 101 equally spaced energy points from −2 to 2 eV with 300 transverse $k$ points, yielding 22,500 configuration–spectrum pairs. Each device’s 0 K reference spectrum was calculated using the same settings. From each transmission spectrum $T_i(E)$, the linear-response conductance at electronic temperature $T_{\mathrm{e}} = 300$ K and chemical potential $\mu = 0$ eV is evaluated as $G/G_0 = \int T_i(E)[-\partial f(E)/\partial E]\,\mathrm{d}E$. In this expression, $G_0 = 2e^2/h$ is the conductance quantum and $f(E)$ is the Fermi–Dirac distribution. Device geometries, additional numerical settings, and computational resources are detailed in the Supplementary Materials (Sections S1.1–S1.2, Tables S1–S2, and Fig. S1).

## B Generation–prediction framework

The generation–prediction framework maps a device reference and lattice temperature to thermal configurations and their transmission spectra [Fig. 2(b)]. NM-Flow samples coefficients of a geometric mode basis and reconstructs a displacement field. The resulting atomic configuration is

$$\boldsymbol{u} \sim p_\theta(\boldsymbol{u}|\boldsymbol{R}_0, \boldsymbol{Z}, T_{\mathrm{l}}, L), \quad \hat{\boldsymbol{r}}_{\mathrm{i}} = \boldsymbol{r}_i^0 + m_i\boldsymbol{u}_i. \tag{3}$$

In this formulation, $R_0$ and $Z$ denote the 0 K atomic coordinates and atomic identities, $T_l$ is the lattice temperature, $L$ is the channel length, and $\theta$ represents the generator parameters. The displacement $u_i$ of atom $i$ is applied to its reference position $r_i^0$ through a binary mask $m_i$, which is one for movable channel atoms and zero for equilibrium electrode atoms. Using the generated configuration $\hat{R}$, the predictor combines local atomic features with ordered axial and boundary information to estimate the transmission spectrum as

$$\hat{T}(E) = P_\varphi(E, \hat{\boldsymbol{R}}|\mathcal{C}), \quad \mathcal{C} = (\boldsymbol{R}_0, \boldsymbol{Z}, T_{\mathrm{l}}, L, \boldsymbol{T}_0). \tag{4}$$

The conditioning set $\mathcal{C}$ appends the device-specific 0 K spectrum $T_0(E)$ to the geometric and thermal inputs, and $\varphi$ represents the predictor parameters. Repeated generation and prediction within the coupled NM–BA cascade provide thermal configurations and their transmission statistics.

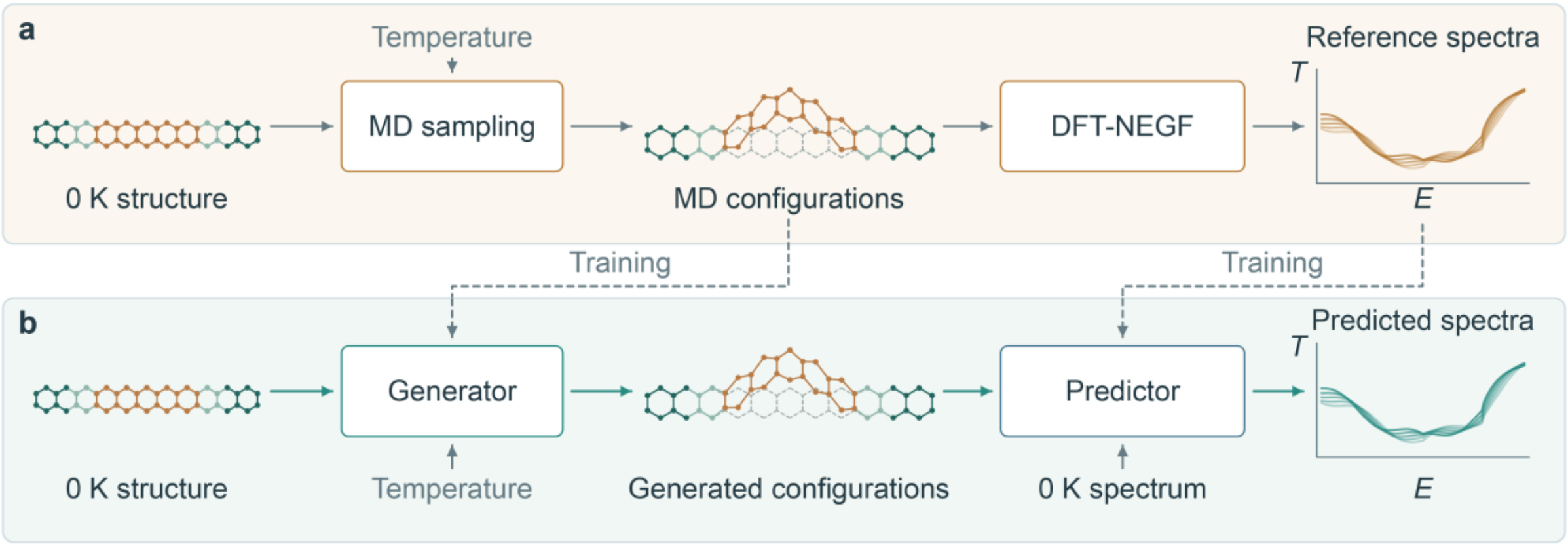

**Figure 2.** Reference calculations and the generation–prediction workflow. (a) MD sampling from the 0 K structure provides thermal configurations for DFT–NEGF transmission calculations. (b) NM-Flow generates thermal configurations and the predictor estimates their spectra. Both models use the 0 K structure and lattice temperature as conditions, with the 0 K spectrum additionally supplied to the predictor.

To evaluate generalization across unseen temperatures and channel lengths, separate group-holdout protocols are used for configuration generation and spectral prediction. For configuration generation, all conditions associated with device L4 or a lattice temperature of 300 K are held out as whole groups, yielding 13 held-out conditions for distributional evaluation. For spectral prediction, both the target temperature and channel-length groups are withheld in each fold across five held-out conditions (Supplementary Table S5). Large-ensemble NM–BA screening is subsequently performed on device L4 at 300 K, which belongs to the held-out set under both protocols.

The generator and predictor are trained in stages using structural and spectral supervision. First, the generator is pretrained on MD-derived targets using coefficient flow matching,[27] scale fitting, and structural losses, while the predictor learns from paired MD configurations and NEGF spectra. Next, the predictor is adapted with the generator fixed using paired spectral losses and ensemble losses. These ensemble terms match the mean, standard deviation, and quantiles of generated spectra to MD–NEGF targets at each device and temperature. Finally, restricted joint refinement updates the predictor and selected generator amplitude and calibration parameters while retaining MD-configuration spectral and structural supervision. During this stage, the mean-arch and coefficient-flow networks remain frozen, and checkpoints are selected on the validation set. Once trained, NM-Flow generates thermal configurations by sampling modal coefficients directly. Computing environments, baseline implementations, loss functions, optimization settings, metric definitions, and the timing benchmark protocol are detailed in the Supplementary Materials (Sections S2–S3 and Tables S3–S7).

# III Results and discussion

## A Normal-mode configuration generation

Confining thermal lattice displacements to the active channel in a low-dimensional analytic basis lets NM-Flow represent collective deformations far more compactly and physically than atom-resolved residual flows [Fig. 3(a)]. Both the harmonic–residual (HR) baseline and NM-Flow take the 0 K reference coordinates $R_0$, lattice temperature $T_{\mathrm{l}}$, and channel length $L$ as inputs. Yet they parameterize thermal displacements in fundamentally distinct ways. HR combines a global sine-mode harmonic field $u_{\mathrm{h}}$ from an amplitude network with an atom-resolved correction $u_{\mathrm{r}}$, giving

$$\Delta r_{\mathrm{HR}} = m \odot (u_{\mathrm{h}} + u_{\mathrm{r}}), \;\; u_{\mathrm{h}} = \Phi_{\mathrm{H}} c_{\mathrm{h}}. \tag{5}$$

The binary movable-atom mask $m$ holds the electrodes at $R_0$ to yield $R_{\mathrm{T}} = R_0 + \Delta r_{\mathrm{HR}}$. A four-layer equivariant graph neural network[28] with feature-wise linear modulation (FiLM)[29] integrates the residual term $u_{\mathrm{r}}$ over 16 Euler steps. Because the residual branch acts independently on every movable coordinate, HR must learn a smooth transition to the equilibrium electrodes empirically across all $3N_{\mathrm{mov}}$ degrees of freedom. NM-Flow instead sums sampled stochastic coefficients $c_{\mathrm{s}}$ with learned deterministic mean-arch coefficients $c_{\mathrm{a}}$ under a length-dependent mode mask $m_K$. This mask selects $3K(L)$ active coefficients across three Cartesian axes from 24 candidate modes per direction. Each active coefficient weights an analytic clamped-beam basis function $\varphi_k(q)$ evaluated along the normalized axial coordinate $q$, reconstructing the displacement field as

$$u_{\mathrm{NM}} = \Phi W_L c, \;\; c = (c_{\mathrm{s}} + c_{\mathrm{a}}) \odot m_K, \tag{6}$$

where $\Phi$ evaluates the clamped basis at the reference positions and the diagonal matrix $W_L$ assigns unit weight to modes 1 through 4 and 0.35 to the remaining active modes. Applying spatial and directional calibration, displacement capping, and electrode masking to $u_{\mathrm{NM}}$ yields the final displacement $\Delta r$ and thermal configuration $R_{\mathrm{T}} = R_0 + \Delta r$. Every clamped-beam function vanishes with zero displacement and zero slope at both channel endpoints, enforcing admissible electrode-boundary geometry by construction. This basis also reduces generative dimensionality up to fourfold (fourfold across L2–L5, from 192 movable Cartesian components to 48 active modal coefficients for L5, Supplementary Table S3).

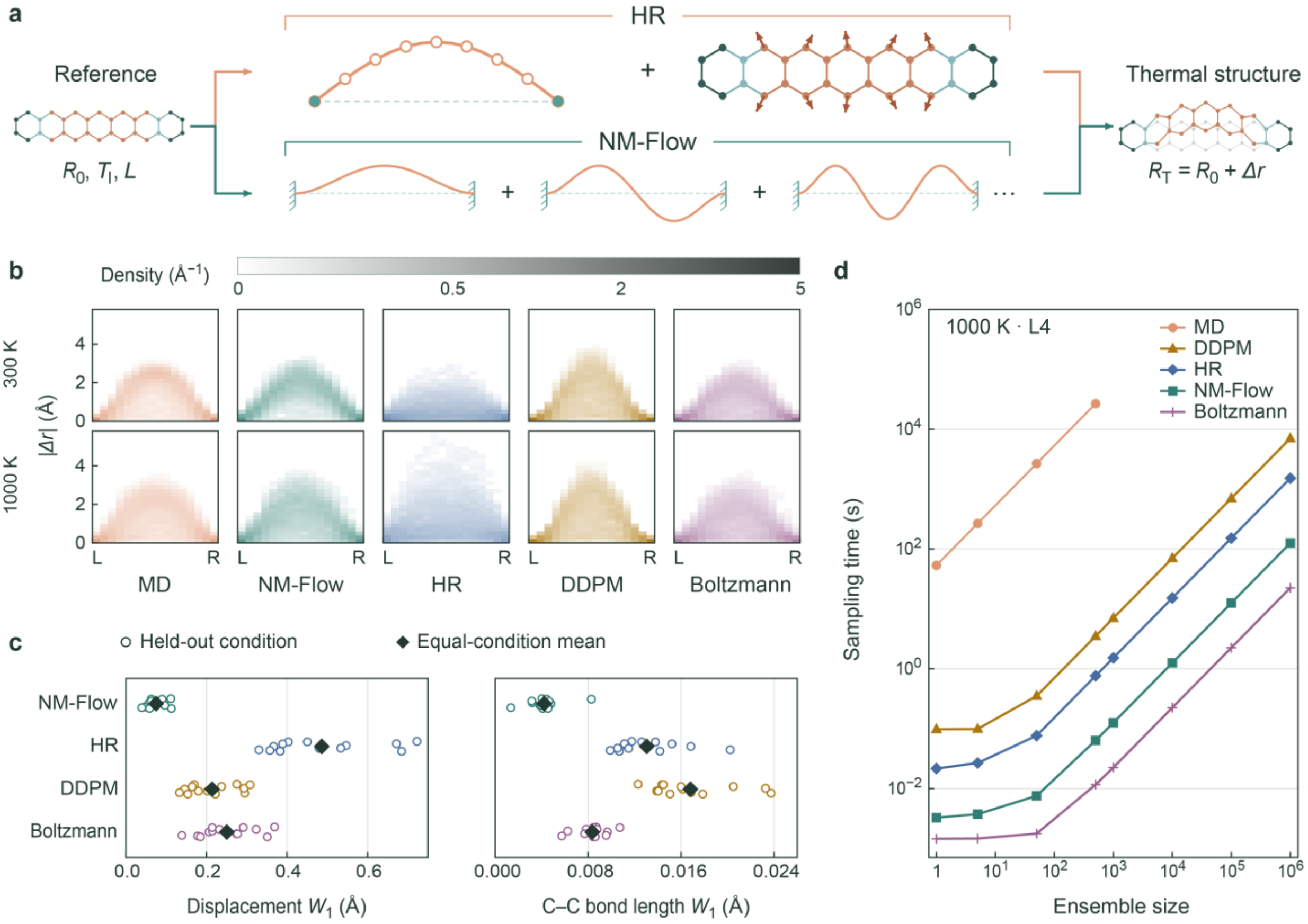

**Figure 3.** Normal-mode configuration generation and benchmark performance. (a) Both generators displace the same reference structure. The harmonic–residual (HR) generator adds atomwise corrections to a harmonic field (top), whereas NM-Flow combines collective clamped modes with sampled coefficients (bottom). (b) Displacement magnitude $|\Delta r|$ density across the channel between the left (L) and right (R) electrode boundaries for L4 at 300 and 1000 K. (c) Displacement (left) and C–C bond-length (right) $W_1$ distances across held-out conditions (open circles) and equal-condition means (filled diamonds). (d) Post-training sampling time versus ensemble size for L4 at 1000 K, with classical MD measured up to 500 configurations and neural runtimes beyond $10^3$ configurations scaled linearly from the fixed 64-structure batch benchmark.

Evaluated against HR, a denoising diffusion probabilistic model (DDPM),[30] and a Boltzmann generator,[18] NM-Flow uniquely reproduces both the spatial profile and temperature evolution of MD thermal deformations [Fig. 3(b)]. For device L4, reference MD ensembles form a smooth arch-shaped distribution of atomic displacement magnitude $|\Delta \mathbf{r}|$ along the normalized axial coordinate $q$. This profile vanishes cleanly at both the left and right channel–electrode boundaries (marked L and R, corresponding to $q = 0$ and $q = 1$). Heating from 300 to 1000 K progressively expands the upper envelope and broadens the high-density displacement core across the channel interior. NM-Flow closely mirrors both the compact 300 K arch and its thermal broadening at 1000 K, preserving the continuous spatial decay toward the electrodes. By contrast, HR compresses the central profile at 300 K and suffers severe vertical smearing at 1000 K. Unconstrained per-atom residual drift causes HR to overshoot the MD envelope and accumulate excess displacement density near the electrodes. DDPM overestimates displacement amplitude at 300 K with an overly peaked central distribution and exhibits muted broadening upon heating. Although the Boltzmann generator maintains a smooth arch without boundary artifacts, its 300 and 1000 K density distributions remain nearly indistinguishable. Missing this core broadening reveals a fundamental insensitivity to lattice temperature.

Quantitative distributional benchmarks across the 13 held-out conditions demonstrate that NM-Flow simultaneously achieves the highest accuracy in both collective atomic displacements and local C–C bonding [Fig. 3(c) and Supplementary Fig. S2]. Evaluated by the one-Wasserstein distance $W_1$ against reference MD ensembles, NM-Flow attains an equal-condition mean displacement $W_1$ of 0.08 Å, with individual held-out conditions tightly clustered below 0.12 Å. This accuracy reduces error by nearly threefold relative to DDPM (0.21 Å) and more than threefold relative to the Boltzmann generator (0.25 Å). Relative to HR (0.49 Å), whose held-out errors spread beyond 0.7 Å, the error reduction exceeds sixfold. A parallel margin holds at the covalent-bond scale. Measured by the C–C bond-length $W_1$, NM-Flow achieves an equal-condition mean of 0.004 Å, about half that of the Boltzmann generator (0.008 Å). This value is three to four times lower than those of HR (0.013 Å) and DDPM (0.017 Å). Competing baselines expose a sharp trade-off between length scales, as DDPM degrades local covalent geometry most severely while HR compromises the global displacement field through unconstrained per-atom residuals. Because NM-Flow reconstructs motion from smooth clamped-beam modes, collective bending naturally induces coherent neighbor shifts that preserve local C–C bond statistics across unseen temperatures and channel lengths.

Once trained, NM-Flow overcomes the configurational sampling bottleneck, generating more than $4 \times 10^5$ thermal configurations within the roughly one-minute window required by classical MD for a single structure [Fig. 3(d)]. We benchmarked post-training sampling times on held-out device L4 at 1000 K across ensemble sizes from $1$ to $10^6$ configurations, excluding one-time reference dataset generation and model training costs that are amortized across unseen conditions (Supplementary Tables S2 and S7). Classical MD scales linearly from 53 s per configuration to $2.7 \times 10^4$ s for 500 configurations and extrapolates to $5.3 \times 10^7$ s for one million structures. All neural generators show a nearly flat overhead region at small batch sizes before scaling linearly with ensemble size, yet iterative architectures remain substantially slower than direct modal sampling. At $10^6$ configurations, DDPM requires $7.0 \times 10^3$ s and HR requires $1.5 \times 10^3$ s because both rely on repeated iterative integration steps for every structure. By sampling low-dimensional modal coefficients directly without multistep trajectory integration, NM-Flow generates 500 configurations in 0.064 s and one million configurations in $1.3 \times 10^2$ s. This direct sampling runs 12 times faster than HR and 56 times faster than DDPM. Although the Boltzmann generator attains the shortest runtime (23 s for $10^6$ structures), its insensitivity to lattice temperature and larger distributional errors limit its physical reliability. NM-Flow therefore achieves the strongest combination of structural fidelity and high-throughput efficiency, turning ensembles of $10^4$ to $10^6$ thermal configurations into a routine calculation.

## B Boundary-aware spectral prediction

The boundary-aware (BA) predictor resolves configuration-dependent quantum transport through a dual-branch, energy-queried architecture anchored at 0 K [Fig. 4(a)]. This design pairs local atomic environments with long-range axial and electrode context across thermally distorted channels. Given a thermal configuration $R$ and lattice temperature $T_{\mathrm{l}}$, four PaiNN message-passing layers extract local equivariant atomic features using 0 K neighbor connectivity and displaced edge vectors. The local branch aggregates movable-atom scalar features through mean, maximum, and attention pooling. FiLM conditioned on the 0 K reference spectrum $T_0$ then modulates this representation to predict a local spectral correction $\Delta T_{\mathrm{loc}}$. Finite-cutoff message passing and global pooling discard the spatial ordering of deformations across extended devices. A parallel axial branch therefore organizes atomic features, displacements, and reference geometry into 12 ordered interior tokens ($a_1$ through $a_{12}$) flanked by left and right electrode tokens ($b_{\mathrm{L}}$ and $b_{\mathrm{R}}$). After adding axial position and token-type encodings $P$, a single four-head self-attention layer mixes this sequence along the channel. Four-head cross-attention then employs 101 energy queries $Q(E)$ conditioned on energy, $T_0$, lattice temperature, and channel length to extract an energy-resolved axial correction $\Delta T_{\mathrm{ax}}(E)$,

$$A = SelfAttn([b_L, a_1, a_2, \ldots, a_{12}, b_R] + P), \quad \Delta T_{ax}(E) = f_{ax}[MHA(Q(E), A, A)]. \tag{7}$$

Multi-head attention (MHA)[31] queries the mixed token sequence $A$, and $f_{\mathrm{ax}}$ projects the output to a scalar correction at each energy. The local and axial corrections combine with a learned gain $\lambda$ through a bounded mapping $B(x) = s \tanh(x/s)$, a scaled softplus operator $S$, and a displacement gate $g(\Delta r)$, yielding

$$T_{\mathrm{BA}} = T_0 + g(\Delta r)\{S[T_0 + B(\Delta T_{loc} + \lambda \Delta T_{ax})] - T_0\}. \tag{8}$$

All operators act elementwise over the 101-point energy grid for the atomic displacement $\Delta r = R - R_0$. Because the displacement gate $g(\Delta r)$ vanishes identically at $\Delta r = 0$, the predictor enforces exact recovery of the 0 K reference spectrum in the undeformed limit. At finite displacement, it routes electrode-to-electrode structural variations directly into every transport energy.

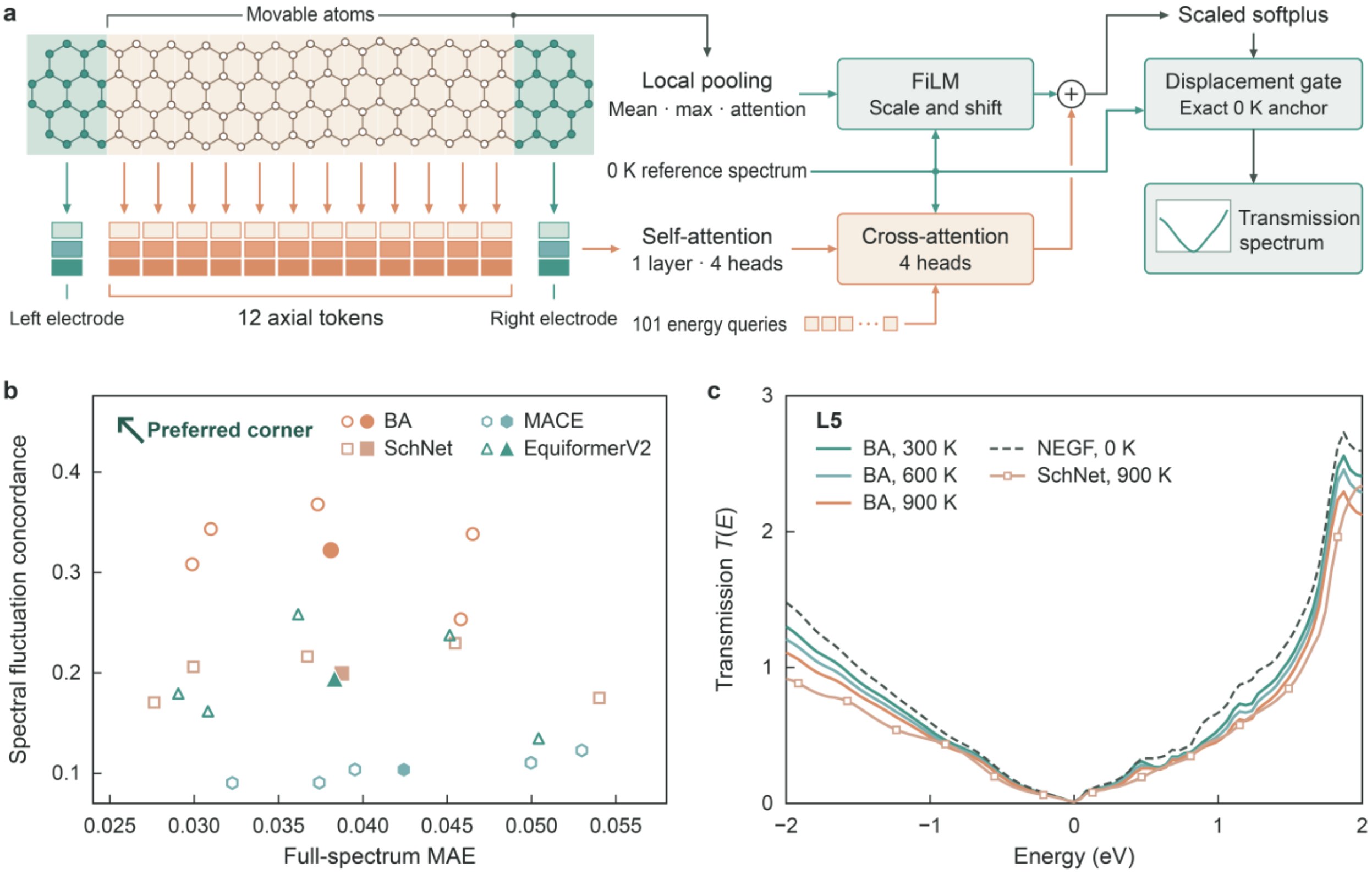

**Figure 4.** Boundary-aware spectral prediction and cross-architecture benchmarks. (a) Schematic of the boundary-aware (BA) predictor. (b) Spectral fluctuation concordance versus full-spectrum MAE across the five held-out conditions (open symbols) and their equal-condition means (filled symbols). (c) Predicted transmission spectra $T(E)$ of the extrapolated device L5 as a function of energy $E$ at 300, 600, and 900 K, compared with the 0 K NEGF reference and SchNet at 900 K.

Benchmarking against representative invariant and equivariant graph neural networks reveals that BA matches leading full-spectrum accuracy while uniquely resolving configuration-to-configuration spectral fluctuations [Fig. 4(b) and Supplementary Fig. S3]. Across the five held-out conditions, BA attains a mean full-spectrum mean absolute error (MAE) of 0.038, matching EquiformerV2[32] (0.038) and SchNet[33] (0.039) while improving upon MACE[34] (0.042). Its error spread across conditions is also narrower than those of both SchNet and MACE. A decisive separation emerges in spectral fluctuation concordance, which quantifies how faithfully a predictor reproduces individual-configuration deviations around the ensemble mean. BA lies closest to the preferred upper-left corner with a mean concordance of 0.32 and individual held-out values spanning 0.25 to 0.37. Its mean exceeds SchNet (0.20) by 62% and EquiformerV2 (0.19) by 66%, reaching 3.1 times the MACE mean (0.10). Even the lowest single-condition concordance of BA (0.25) lies well above the mean of every competing baseline. This margin reflects the nonlocal physics of quantum transport across two-terminal devices. Coherent transmission depends on continuous scattering pathways linking both electrodes. Global pooling of finite-cutoff atomic messages captures average thermal suppression yet obscures the axial deformation patterns separating high-transmission and low-transmission configurations within an ensemble. Routing ordered axial and electrode tokens through energy-queried cross-attention allows BA to resolve these long-range configurational correlations directly (paired ablations in Supplementary Fig. S4).

Spectral predictions on the extrapolated longest device L5 confirm that BA preserves physically consistent thermal suppression across the full energy range where local message-passing architectures systematically drift [Fig. 4(c)]. Relative to the 0 K NEGF reference, BA produces a smooth and monotonic reduction in transmission $T(E)$ as lattice temperature rises from 300 to 600 and 900 K. Both the transmission minimum near the Dirac point ($E = 0$ eV) and the progressive attenuation of the high-energy peak near 1.9 eV match the reference MD–NEGF thermal trend. At 900 K, SchNet deviates consistently downward from BA across both negative and positive energies. This drift depresses transmission toward $-2$ eV and distorts the rising transport shoulder between 1.0 and 1.9 eV. The 40.6 Å channel of L5 exceeds the finite interaction cutoff of local message passing. Pooling atomic features alone therefore cannot propagate long-range thermal bending and electrode-boundary effects across the device at elevated temperatures. Coupling ordered axial tokens and electrode states with energy-queried cross-attention enables BA to maintain consistent spectral predictions under simultaneous heating and length extrapolation.

## C Thermally induced conductance extremes

After restricted joint refinement, scaling the coupled NM–BA cascade 100-fold resolves the complete asymmetric conductance distribution of held-out device L4 at 300 K [Fig. 5(a)]. This expanded ensemble also uncovers rare low-conductance tails inaccessible to conventional MD–NEGF sampling. Across 50,000 generated configurations, the NM–BA histogram reproduces the left-skewed 500-snapshot MD–NEGF profile and shared modal peak centered at $G/G_0 = 0.0568$ while eliminating finite-sample bin noise. Four independent 500-configuration draws from the NM–BA ensemble show bin-to-bin scatter spanning the offset between the two histograms. Minor peak-height differences therefore arise primarily from finite-sample variance inherent to 500-snapshot ensembles rather than large distributional distortion. In the tail regions, the 500 MD–NEGF snapshots span $G/G_0 = 0.0453$ to 0.0591. By contrast, the 50,000-configuration ensemble extends the low-conductance tail down to $G/G_0 = 0.0364$ against a sharp upper boundary at 0.0602 (Supplementary Table S8). To test whether these rare predictions represent physically authentic transport states without selection bias, we performed direct first-principles DFT–NEGF verification. Eight candidates were randomly selected from the lowest 1% conductance tail (LC1 through LC8) alongside eight from the highest 1% tail (HC1 through HC8).

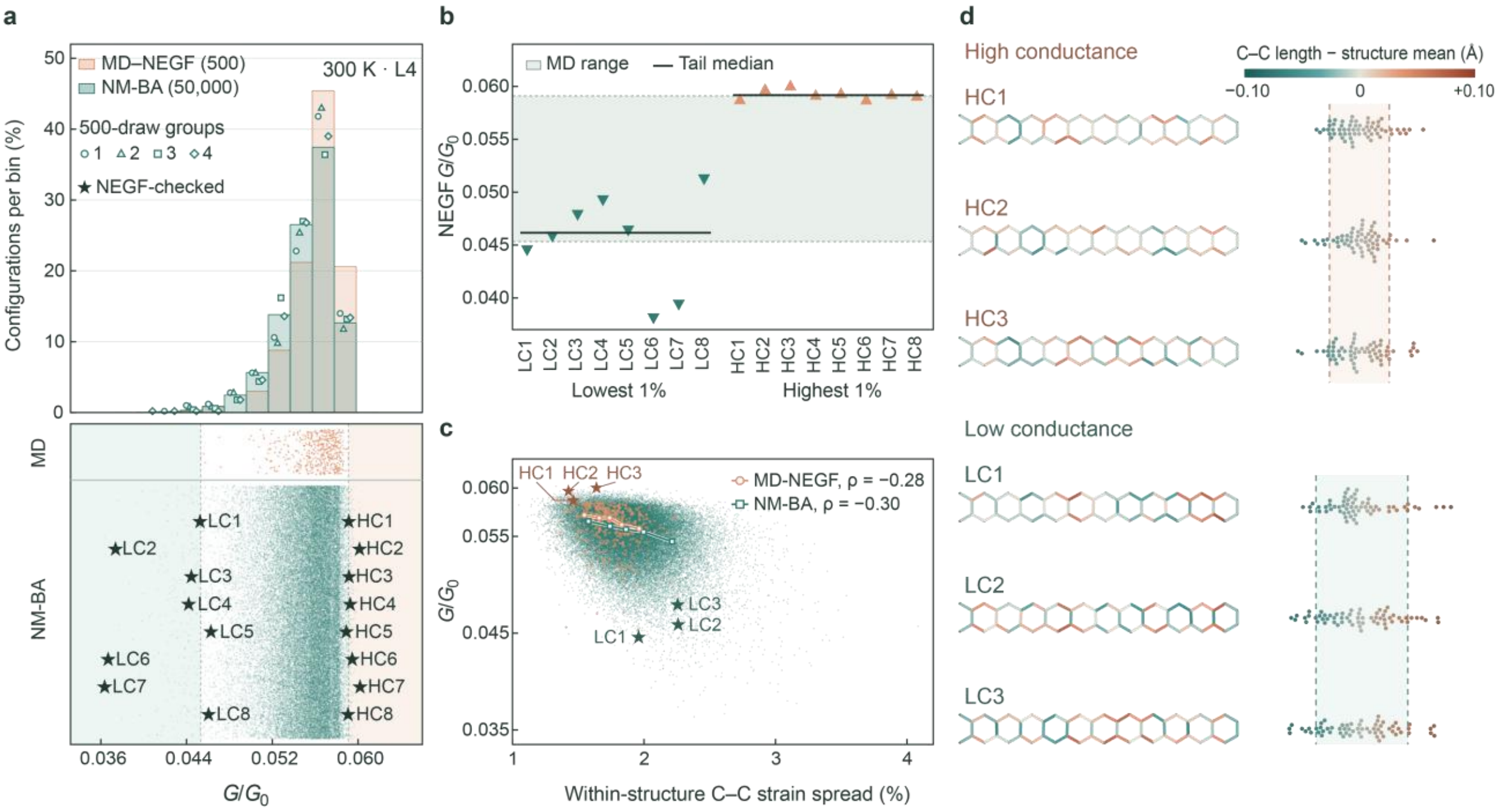

**Figure 5.** Large-ensemble conductance screening and thermally induced extremes for device L4 at 300 K. (a) Conductance $G/G_0$ distributions from 50,000 NM–BA configurations, 500 MD–NEGF snapshots, and four 500-configuration draws (top), with individual samples highlighting randomly selected lowest-1% (LC1–LC8) and highest-1% (HC1–HC8) candidates verified by DFT–NEGF (bottom). (b)

DFT–NEGF conductance of the selected tail candidates compared with the 500-snapshot MD range (shading) and tail medians (horizontal lines). (c) Conductance $G/G_0$ versus within-structure C–C strain spread with binned medians, highlighting candidates HC1–HC3 and LC1–LC3. (d) Real-space maps of C–C bond-length deviations relative to each structure mean and aligned per-bond deviation distributions with shaded dispersion bands (dashed boundaries) for high-conductance (HC1–HC3, top) and low-conductance (LC1–LC3, bottom) configurations.

Independent DFT–NEGF calculations on the randomly selected tail candidates confirm that NM–BA discovers genuinely extreme transport states extending beyond the entire 500-snapshot MD–NEGF range [Fig. 5(b) and Supplementary Table S9]. The eight high-tail candidates (HC1 through HC8) cluster tightly at the upper boundary with a median of $G/G_0 = 0.0592$. Five of these configurations (HC2, HC3, HC4, HC5, and HC7) edge past the MD maximum up to 0.0600. This narrow clustering reflects a physical upper ceiling imposed by minimally distorted channels approaching ideal graphene transport. In the lowest 1% tail (LC1 through LC8), first-principles calculations verify pronounced conductance suppression spanning $G/G_0 = 0.0381$ to 0.0513 with a median of 0.0462. Three structures fall below the 500-snapshot MD minimum of 0.0453, namely LC6 (0.0381), LC7 (0.0394), and LC1 (0.0446). Compared with the tightly bounded high-conductance frontier, the wider conductance spread among the low-tail candidates reflects the broader variety of thermal lattice distortions that suppress transmission. Validating these unbiased random draws directly with DFT–NEGF establishes that NM–BA captures physically authentic rare conformations governing extreme-value transport behavior rather than producing neural-network extrapolation artifacts.

Statistical analysis across the 50,000-configuration ensemble identifies within-structure C–C bond-strain heterogeneity as a key structural correlate of thermally induced conductance suppression [Fig. 5(c)]. Plotting $G/G_0$ against within-structure C–C strain spread reveals a consistent inverse Spearman correlation in both MD–NEGF ($\rho = -0.28$) and the 50,000-configuration NM–BA ensemble ($\rho = -0.30$). Across their shared quintile-median domain from 1.6% to 2.0% strain spread, the binned median trajectories of both datasets overlap closely and slope downward in tandem. This agreement confirms that the cascade reproduces the intrinsic first-principles structure–transport coupling. Increasing the ensemble size by two orders of magnitude extends this relationship well beyond the reach of 500-snapshot MD. Whereas the 500 MD snapshots span 1.3% to 2.4% strain spread, the 50,000 generated configurations cover 1.0% to 4.1%.

At this scale, the generated ensemble populates a continuous high-heterogeneity regime while resolving the sparse low-conductance floor beneath it. The independently verified candidates separate cleanly along this structural coordinate. Highlighted high-conductance structures HC1 through HC3 span 1.4% to 1.6% strain spread, whereas low-conductance structures LC1 through LC3 shift to 2.0% to 2.3% within the suppressed-conductance tail.

Real-space bond-length mapping confirms that representative low-conductance structures exhibit broader C–C bond-length dispersion than their high-conductance counterparts [Fig. 5(d)]. Relative to each structure’s mean C–C bond length, the high-conductance configurations HC1 through HC3 retain comparatively uniform covalent geometry across the channel with per-bond deviations tightly concentrated within a narrow shaded dispersion band. Their bond-length standard deviations remain small at about 0.02 Å. By contrast, the low-conductance configurations LC1 through LC3 exhibit pronounced bond-length contrast across the channel, with more bonds markedly compressed or stretched relative to the structure mean. Correspondingly, broader per-bond distributions span a wider dispersion band. Vertically aligning the six per-bond distributions highlights this widening directly, showing why thermal configurations sampled at the same lattice temperature span distinct conductance regimes. Pairing physics-constrained modal generation with fluctuation-resolved spectral prediction in NM–BA thus enables quantitative screening and structural attribution of extreme transport states in finite-temperature nanoscale devices.

## IV Conclusions

By combining open-boundary device principles with generative modeling and graph neural networks, we developed a framework for finite-temperature quantum transport in nanoscale channels. In NM-Flow, describing thermal lattice motion with smooth clamped-beam modes cuts the number of generated variables by up to fourfold while respecting equilibrium electrode boundaries. Pairing this compact generator with the BA predictor preserves consistent thermal trends when extrapolating to unseen longer channels beyond the local interaction cutoff, where standard finite-cutoff graph models begin to drift. After restricted joint refinement, the coupled NM–BA cascade reaches beyond ensemble averages to resolve full asymmetric conductance distributions, confirming both the upper transport ceiling and worst-case low-conductance states down to $G/G_0 = 0.0381$ via DFT–NEGF. Analyzing these extreme structures reveals that spatial heterogeneity in internal C–C bond strain plays a central role in suppressing transport.

Because NM–BA builds on general device geometry and open-boundary constraints rather than material-specific rules, it extends naturally to broader device architectures, including two-dimensional semiconductors and metal–semiconductor contacts. At a prescribed channel geometry, replacing preset trigonometric or analytic beam functions with physics-derived vibrational eigenmodes from force-constant or dynamical matrices can generalize modal sampling to channels with substrates, defects, or layered interfaces. Training on machine-learned interatomic potentials and incorporating finite bias, electrostatic gating, or inelastic scattering would further capture realistic operating conditions, while active learning could focus first-principles calculations on rare tail configurations. By shifting atomistic transport modeling from small-sample averages to distribution-level variability, this work provides a practical foundation at the intersection of condensed matter physics, nanoelectronics, and scientific machine learning.

## Acknowledgments

This work was supported by the National Natural Science Foundation of China (12374025), BUPT AI4S (AI for Science) Exploration Program (2025AI4S01), and BUPT Rongchuang Program (RCXM-2025-036).

# SUPPLEMENTARY MATERIALS

# S1. Reference MD–NEGF Dataset and Computational Setup

## S1.1 Device geometries and classical molecular dynamics sampling

Five two-terminal graphene devices (L1 through L5) were modeled as finite active channels connected directly to two semi-infinite graphene electrodes along the transport axis $z$. The orthogonal simulation cell uses vacuum spacing $a = 30.0$ Å along the out-of-plane direction $x$ and periodic width $b = 4.2629$ Å along the transverse direction $y$. Each semi-infinite electrode consists of a four-atom periodic graphene unit cell of length 2.4612 Å repeated along $z$. Two fixed buffer layers (four carbon atoms) are included at each channel–electrode interface to preserve electrode periodicity and smooth electrostatic matching. The active channel length $L$ is defined as the axial spacing between the innermost fixed layers, $L = z_{\mathrm{R,in}}^{0} - z_{\mathrm{L,in}}^{0}$, leaving $N_{\mathrm{mov}} = N - 8$ thermally movable carbon atoms in the active channel. Complete geometric parameters for devices L1–L5 are listed in Table S1.

**Table S1.** Geometric parameters and carbon-atom counts for two-terminal graphene devices L1–L5. All cells share out-of-plane vacuum $a = 30.0$ Å, transverse width $b = 4.2629$ Å, and four-atom periodic electrode units of length 2.4612 Å.

| Device | Channel $L$ (Å) | Central cell $c$ (Å) | Total $N$ | Movable $N_{\mathrm{mov}}$ | Fixed (L + R) | $z_{\mathrm{L,in}}^{0}$ / $z_{\mathrm{R,in}}^{0}$ (Å) |
| --- | ---: | ---: | ---: | ---: | --- | ---: |
| L1 | 11.0754 | 14.7672 | 24 | 16 | 4 + 4 | 1.8459 / 12.9213 |
| L2 | 15.9978 | 19.6896 | 32 | 24 | 4 + 4 | 1.8459 / 17.8437 |
| L3 | 20.9202 | 24.6120 | 40 | 32 | 4 + 4 | 1.8459 / 22.7661 |
| L4 | 25.8426 | 29.5344 | 48 | 40 | 4 + 4 | 1.8459 / 27.6885 |
| L5 | 40.6098 | 44.3016 | 72 | 64 | 4 + 4 | 1.8459 / 42.4557 |

Classical molecular dynamics (MD) trajectories were generated using the Tersoff carbon interatomic potential and a 1.0 Å Verlet neighbor-list buffer. Sampling was performed in the canonical (NVT) ensemble using a Langevin thermostat with a 1 fs integration time step and a friction rate of 0.01 $\mathrm{fs}^{-1}$ across nine lattice temperatures from $T_{\mathrm{l}} = 200$ to 1100 K in 100 K increments (excluding 400 K). For each of the 45 device–temperature conditions, 500 independent runs were initialized from the 0 K reference geometry with Maxwell–Boltzmann atomic velocities sampled at $T_{\mathrm{l}}$ after removing center-of-mass momentum. Each trajectory ran for 10 ps (10,000 steps), and its final configuration was retained for electronic transport calculation. Thermal lattice vibrations were confined to the active channel while electrode atoms remained at their equilibrium lattice positions to maintain open-boundary electrode periodicity.

## S1.2 DFT–NEGF calculations, numerical settings, and computational resources

Zero-bias coherent elastic transmission spectra of all 22,500 sampled configurations and five 0 K reference structures were calculated using density-functional theory combined with the nonequilibrium Green’s-function (DFT–NEGF) method. Calculations employed the Perdew–Burke–Ernzerhof (PBE) exchange–correlation functional, PseudoDojo scalar-relativistic norm-conserving pseudopotentials, and the corresponding Medium numerical atomic-orbital (NAO) basis sets (13 orbitals per carbon atom with four valence electrons). Self-consistent field (SCF) calculations used a 55 Hartree density-mesh cutoff, a $1 \times 7 \times 51$ Monkhorst–Pack $k$-point grid for the electrodes, Fermi–Dirac occupations at an electronic temperature of 300 K, Pulay mixing with damping factor 0.1, and a maximum of 1,000 SCF steps under the default density-matrix convergence tolerance. The electrostatic potential was obtained with a parallel conjugate-gradient Poisson solver using Neumann boundary conditions along $x$, periodic boundary conditions along $y$, and Dirichlet boundary conditions along $z$ in the central region, together with a 30-point semicircular complex-energy contour. Transmission spectra $T_i(E)$ were evaluated on 101 equally spaced energy points from −2.0 to 2.0 eV (spacing 0.04 eV) referenced to the average electrode Fermi level using 300 transverse $k$ points and recursion self-energies with an infinitesimal imaginary part of $10^{-6}$ eV.

From each transmission spectrum $T_i(E)$, the linear-response conductance at electronic temperature $T_{\mathrm{e}} = 300$ K and chemical potential $\mu = 0$ eV was evaluated via composite trapezoidal quadrature on the 101-point energy grid,

$$G_i / G_0 = \int T_i(E)\, w(E)\, \mathrm{d}E \approx \sum_{j=0}^{99} [(E_{j+1} - E_j) / 2]\, (T_{ij} w_j + T_{i,j+1} w_{j+1}), \tag{S1}$$

$$w(E) = -\partial f(E)/\partial E = \{4k_\mathrm{B}T_\mathrm{e} \cosh^2[(E - \mu) / (2k_\mathrm{B}T_\mathrm{e})]\}^{-1}, \tag{S2}$$

where $G_0 = 2e^2/h$ is the conductance quantum and $k_\mathrm{B} = 8.617333 \times 10^{-5}$ eV $K^{-1}$. Refining the integration mesh from 101 to 8,001 linearly interpolated points changes the 300–1100 K conductance reduction of device L5 by less than 0.05 percentage points (−19.15% versus −19.11%), confirming quadrature convergence. Per-configuration MD (including trajectory integration, force evaluation, and I/O overhead) and DFT–NEGF wall-clock costs under uniform 36-process MPI parallelization are summarized in Table S2, where DFT standard deviations reflect timing intervals across the 500 self-consistent evaluations per device. Mean linear-response conductance and 5th–95th percentile intervals across all 45 device–temperature conditions (L1–L5 from 200 to 1100 K) are plotted in Figure S1.

**Table S2.** Per-configuration wall-clock computational costs for reference classical MD (10 ps trajectories) and DFT–NEGF transmission calculations across devices L1–L5 under uniform 36-process MPI execution (averaged over 500 independent configurations per device at $T_\mathrm{l} = 1000$ K).

| Device | Channel $L$ (Å) | Movable $N_\mathrm{mov}$ | MD / config (s) | DFT / config (s) | Transm. / config (s) | Total / config (s) |
| --- | ---: | ---: | ---: | ---: | ---: | ---: |
| L1 | 11.1 | 16 | 50.71 | 41.33 ± 4.32 | 17.83 | 109.87 |
| L2 | 16.0 | 24 | 51.79 | 63.31 ± 6.57 | 21.13 | 136.23 |
| L3 | 20.9 | 32 | 52.25 | 74.75 ± 5.82 | 23.09 | 150.08 |
| L4 | 25.8 | 40 | 53.37 | 95.56 ± 5.30 | 27.02 | 175.95 |
| L5 | 40.6 | 64 | 53.90 | 189.61 ± 23.32 | 33.56 | 277.07 |

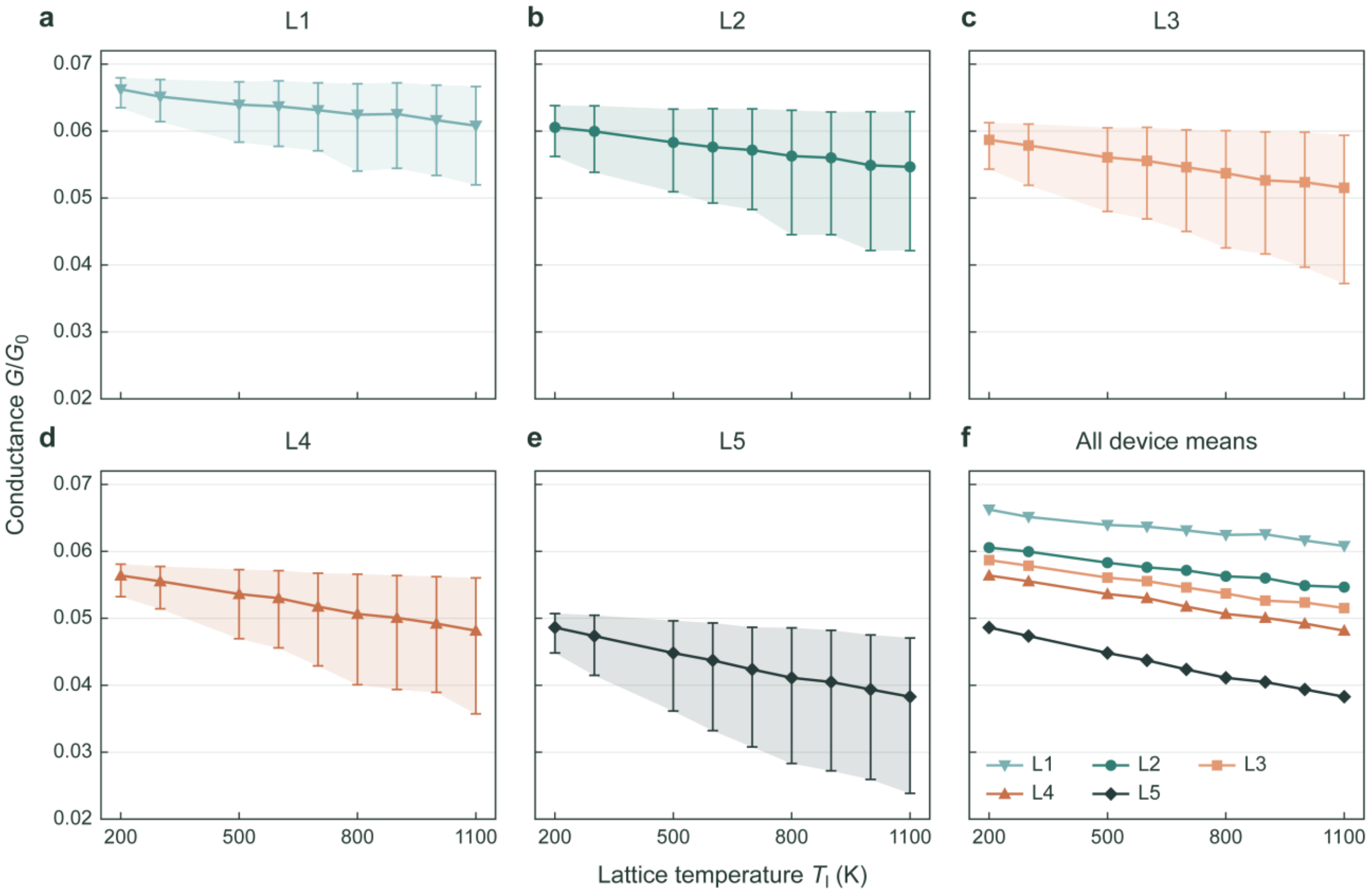

**Figure S1.** Reference linear-response conductance $G/G_0$ ($T_\mathrm{e} = 300$ K, $\mu = 0$ eV) across all five two-terminal graphene devices (L1–L5) and nine lattice temperatures (200–1100 K). (a–e) Condition means (symbols) with 5th–95th percentile error bars and shaded bands computed over 500 MD–NEGF configurations per condition for devices L1 through L5. (f) Overlaid mean conductance trajectories for all five devices.

# S2. Model Formulations and Baseline Implementations

## S2.1 Normal-mode coefficient flow (NM-Flow)

NM-Flow maps reference atomic coordinates $R_0$, lattice temperature $T_\mathrm{l}$, and channel length $L$ to thermal lattice displacements confined to the active channel. Atomic coordinates along the transport axis $z$ are converted to normalized axial positions $q_i = m_i\ \mathrm{clip}[(z_i^0 - z_{\mathrm{L,in}}^0) / L, 0, 1]$, where $m_i \in \{0, 1\}$ masks equilibrium electrode atoms. Each candidate basis function $\varphi_k(q)$ ($k = 1, \ldots, 24$ per Cartesian axis) is the $k$-th clamped–clamped Euler–Bernoulli beam eigenmode normalized to unit peak amplitude over 4,001 equally spaced axial points,

$$\cos \beta_k \cosh \beta_k = 1, \quad \sigma_k = (\cosh \beta_k - \cos \beta_k) / (\sinh \beta_k - \sin \beta_k), \tag{S3}$$

$$f_k(q) = ½[(1 - \sigma_k) \exp(\beta_k q) + (1 + \sigma_k) \exp(-\beta_k q)] - \cos(\beta_k q) + \sigma_k \sin(\beta_k q), \tag{S4}$$

$$\Phi_{ik} = m_i f_k(q_i) / \max\nolimits_{0 \le j \le 4000} |f_k(j / 4000)|. \tag{S5}$$

The roots $\beta_k$ are obtained to double precision via 60 Newton iterations initialized at $(k + ½)\pi$. Every basis function satisfies $f_k(0) = f_k(1) = 0$ and $f_k'(0) = f_k'(1) = 0$, enforcing zero displacement and zero slope at both channel–electrode interfaces by construction. A length-dependent mode mask $m_{K,k} = \mathbf{1}_{k \le K(L)}$ (assembled across Cartesian axes as $m_\mathrm{K}$, main-text Eq. 6) with $K(L) = \mathrm{clip}(\lfloor L / 2.462 \rfloor, 5, 24)$ selects active modes per direction, and the diagonal weight matrix $W_\mathrm{L}$ assigns unit weight to modes 1 through 4 and 0.35 to higher active modes. Table S3 summarizes the resulting modal dimensionality across devices L1–L5, yielding fourfold dimensionality reduction for L2–L5 (from 192 movable Cartesian coordinates to 48 modal coefficients for L5) and 3.2-fold reduction for the shortest channel L1 under the five-mode lower bound.

**Table S3.** Active modal dimensionality and compression ratio across devices L1–L5 under the clamped-beam cutoff $K(L) = \mathrm{clip}(\lfloor L / 2.462 \rfloor, 5, 24)$.

| Device | Channel $L$ (Å) | Movable $N_{\mathrm{mov}}$ | Cartesian $3N_{\mathrm{mov}}$ | Candidate / axis | Active $K(L)$ | Active $3K(L)$ | Compression |
| --- | ---: | ---: | ---: | ---: | ---: | ---: | ---: |
| L1 | 11.1 | 16 | 48 | 24 | 5 | 15 | 3.2× |
| L2 | 16.0 | 24 | 72 | 24 | 6 | 18 | 4.0× |
| L3 | 20.9 | 32 | 96 | 24 | 8 | 24 | 4.0× |
| L4 | 25.8 | 40 | 120 | 24 | 10 | 30 | 4.0× |
| L5 | 40.6 | 64 | 192 | 24 | 16 | 48 | 4.0× |

Conditioning encoders aggregate movable-atom species embeddings (width 128) with 128-dimensional sinusoidal temperature embeddings through two-layer SiLU networks (256 → 128 → 128) to parameterize the deterministic mean-arch head $c_\mathrm{a}$ (129 → 64 → 3, predicting the first three out-of-plane modes), the thermal mode-amplitude head $A_{k\alpha} = \max[10^{-3}, m_{K,k} \exp(a_\alpha) \exp(b_\alpha) (T_\mathrm{l}/900)^{1/2} (L/24)^{r_\alpha} k^{-p_\alpha}]$, the directional scaling calibrator $s_\alpha \in [0.15, 4]$, and the conditional coefficient-flow network (328 → 128 → 128 → 72 SiLU). Once trained, stochastic modal coefficients $c_\mathrm{s}$ are sampled directly from calibrated mode-amplitude distributions without multistep trajectory integration, summed with $c_\mathrm{a}$ under the active mode mask $m_\mathrm{K}$, and reconstructed via $u_{\mathrm{NM}} = \Phi\, W_\mathrm{L}\, c$. Smooth spatial and directional calibration transforms $u_{\mathrm{NM}}$ into calibrated per-atom displacements $u'_i$, after which per-atom norm capping at 5.0 Å and electrode masking $m_i$ produce the final thermal configuration,

$$c = (c_\mathrm{s} + c_\mathrm{a}) \odot m_\mathrm{K}, \quad u_{\mathrm{NM}} = \Phi\, W_\mathrm{L}\, c, \quad \Delta r_i = m_i\, u'_i \min(\|u'_i\|, 5) / \max(\|u'_i\|, 10^{-8}). \tag{S6}$$

## S2.2 Generative baselines (HR, DDPM, and Boltzmann generator)

All generative baselines receive identical 0 K reference coordinates $R_0$, lattice temperature $T_\mathrm{l}$, channel length $L$, and movable-atom mask $m$, holding electrode atoms at $R_0$. Architectural configurations for all generators and spectral predictors are summarized in Table S4.

**Harmonic–residual (HR).** The harmonic branch pools 64-dimensional species embeddings through a 64 → 64 → 64 SiLU encoder and predicts mode amplitudes across $K_\mathrm{H} = \mathrm{clip}(\lfloor L / 2.462 \rfloor, 3, 16)$ sine modes $\Phi_{\mathrm{H},ik} = m_i \sin(\pi k\, q_i)$ scaled by $(T_\mathrm{l}/900)^{1/2}$. The residual branch embeds soft mobility and $|u_\mathrm{h}|$ into 128-dimensional node features and integrates a four-layer FiLM-modulated E($n$)-equivariant graph neural network (EGNN, hidden width 128, 64-dimensional Fourier time and temperature embeddings) over 16 uniform Euler steps from standard Gaussian noise, rescaled by training-set residual standard deviations $\sigma_{\mathrm{r}} = (0.061, 0.016, 0.022)$ Å.

**Denoising diffusion probabilistic model (DDPM).** The score network employs six FiLM-modulated EGNN layers of width 128 conditioned on 64-dimensional embeddings of diffusion step $t$ and $T_{\mathrm{l}}/1000$. Training uses 1,000 diffusion steps under a cosine variance schedule ($s = 0.008$, $\beta_t \in [10^{-5}, 0.999]$). Configuration generation uses deterministic 50-step DDIM sampling ($\eta = 0$) with clean-target clipping at ±3 and normalized per-atom norm capping at 8, rescaled by training-set displacement standard deviations (1.38, 0.067, 0.13) Å.

**Boltzmann generator.** Structures are zero-padded to 72 atoms and projected onto an orthonormal basis combining up to six QR-orthogonalized sine modes with eigenvectors of a local periodic covariance kernel ($\sigma_{\mathrm{y}} = 0.95$ Å, $\sigma_{\mathrm{z}} = 1.80$ Å). A ridge-regularized log-RMS preconditioner conditions on $[1, \ln(T_{\mathrm{l}}/700), \ln(D_{\mathrm{b}}/20)]$, where $D_{\mathrm{b}}$ is the axial device span in Å, and six alternating affine coupling layers (507 → 192 → 192 → 432 SiLU, scale bound 0.8 tanh) map masked standard Gaussian draws to displacements in a single inverse pass without importance reweighting.

## S2.3 Boundary-aware (BA) spectral predictor

The BA predictor combines local equivariant message passing with an ordered axial–electrode attention branch anchored at 0 K (main-text Eqs. 7–8). Neighbor connectivity is constructed on the 0 K reference geometry with periodic images along $y$ and $z$ within a 5.0 Å cutoff (maximum 32 neighbors, giving 720, 960, 1,200, 1,440, and 2,160 directed edges for L1–L5). For each thermal configuration, displaced edge vectors $r_{ij} = r_{ij}^0 + d_j - d_i$ are encoded with trainable Bessel radial basis functions and a 5.0 Å cosine cutoff. Initial scalar node features combine atomic-species embeddings, a temperature embedding MLP($T_{\mathrm{l}}/700$), and a local geometric encoder acting on nine bond-strain and boundary descriptors $f_i^{\mathrm{geo}}$ computed over reference bonds in $1.2 < \|r^0\| < 1.75$ Å,

$$f_i^{\mathrm{geo}} = \mathrm{clip}_{[-12,12]}(\langle s\rangle, \langle s^2\rangle^{1/2}, \langle s\, t_{\mathrm{z}}^2\rangle, \langle s\, t_{\mathrm{y}}^2\rangle, 6|\langle h\rangle|, \langle h^2\rangle^{1/2}, |d_{ix}|, \|d_{i,yz}\|, b_i/10), \tag{S7}$$

where $s_{ij} = 20(\|r_{ij}\| / \|r_{ij}^0\| - 1)$, $t_{ij} = r_{ij}^0 / \|r_{ij}^0\|$, $h_{ij} = (d_j - d_i)_{\mathrm{x}}$, and $b_i$ is the normalized graph distance to the nearest fixed electrode atom. After four PaiNN message-passing layers, the local branch aggregates movable-atom scalar features via concatenated mean, max, and softmax-attention pooling and applies FiLM modulation conditioned on the 0 K reference spectrum $T_0$ to yield the local correction $\Delta T_{\mathrm{loc}}$.

In the parallel axial branch, movable atoms are assigned to 12 ordered interior bins $k_i = 1 + \mathrm{clip}(\lfloor 12q_i \rfloor, 0, 11)$ flanked by left ($k = 0$) and right ($k = 13$) electrode tokens formed from the fixed interface layers. Per-atom scalar features, vector norms, axial vector projections, displacements, normalized axial coordinates, and boundary distances are averaged within each non-empty token, concatenated with ($T_{\mathrm{l}}/700$, $L/40$), projected linearly, and summed with learned positional (14 tokens) and token-type (left, interior, right) encodings $P$. A single four-head self-attention layer (pre-LayerNorm, GELU feed-forward network, key-padding mask for empty bins) mixes the 14-token sequence into $A$. For each of the 101 energy points $E$, an energy query $Q_E$ is constructed from 16-dimensional sinusoidal energy encodings, $\ln[\max(T_0(E), 0) + 10^{-8}]$, finite-difference spectral derivative $\mathrm{clip}(D_E T_0, -100, 100)$, $T_{\mathrm{l}}/700$, and $L/40$. Four-head cross-attention followed by a residual GELU feed-forward block and scalar projection $f_{\mathrm{ax}}$ outputs $\Delta T_{\mathrm{ax}}(E)$. The local and axial corrections combine with gain $\lambda$ through the bounded mapping $B(x) = s \tanh(x/s)$, scaled softplus operator $S$, and root-mean-square displacement gate $g(\Delta r) = \tanh(r / \tau)$ with $r = (N_{\mathrm{mov}}^{-1} \sum_{i \in M} \|d_i\|^2)^{1/2}$,

$$T_{\mathrm{BA}}(E) = T_0(E) + g(\Delta r)\, \{S[T_0(E) + B(\Delta T_{\mathrm{loc}}(E) + \lambda\, \Delta T_{\mathrm{ax}}(E))] - T_0(E)\}. \tag{S8}$$

Because $g(0) = 0$ identically in the undeformed limit, exact recovery of the 0 K reference spectrum is guaranteed to numerical precision (verified below $10^{-7}$ across all held-out checkpoints).

### S2.4 Spectral prediction baselines (SchNet, MACE, and EquiformerV2)

SchNet, MACE, and EquiformerV2 were configured under comparable trainable parameter budgets ($\sim 10^5$ parameters across all four spectral predictors) using the same graph construction, 5.0 Å interaction cutoff, input atomic and geometric features, and shared movable-atom mean–max–attention spectral readout head for controlled cross-architecture comparison. SchNet uses three continuous-filter interaction blocks (32 channels, 96 filter channels, 50 Gaussian radial basis functions). MACE uses two higher-order equivariant interaction rounds (24 channels, $l_{\text{max}} = 2$, correlation order 3, 8 Bessel radial basis functions, five-order polynomial cutoff). EquiformerV2 uses two equivariant transformer layers (18 spherical channels, $l_{\text{max}} = 2$, $m_{\text{max}} = 2$, 32 Gaussian radial basis functions, two-head SO(2) attention). All three baseline predictors output the 101-point positive transmission spectrum through a softplus readout initialized from the training-fold mean spectrum.

**Table S4.** Architectural specifications, representations, and sampling or readout schemes for all configuration generators and spectral predictors.

| Model | Backbone architecture | Basis / radial encoding | Sampling / spectral readout |
| --- | --- | --- | --- |
| NM-Flow | GraphEnc (128) + arch/amp/flow MLPs | 24 clamped-beam modes / axis | Direct modal sampling + calibration |
| HR baseline | Harmonic MLP (64) + 4-layer EGNN (128) | 16 sine modes + 5.0 Å graph | 16-step Euler integration |
| DDPM baseline | 6-layer FiLM–EGNN (128) | Cosine schedule (1,000 steps) | 50-step DDIM ($\eta = 0$) |
| Boltzmann generator | 6 affine coupling blocks (192) | QR sine + local covariance kernel | Single-pass inverse flow |
| BA predictor | 4-layer PaiNN + 1-layer 4-head axial Attn | Bessel RBF, 5.0 Å cutoff | 101 energy queries + 0 K-anchored gate |
| SchNet baseline | 3-layer SchNet (32 ch, 96 filters) | 50 Gaussian RBF, 5.0 Å cutoff | Movable-atom pooling + 101-pt softplus |
| MACE baseline | 2-layer MACE (24 ch, $l_{\text{max}} = 2$) | 8 Bessel RBF, 5.0 Å cutoff | Movable-atom pooling + 101-pt softplus |
| EquiformerV2 baseline | 2-layer EquiformerV2 (18 ch, $l_{\text{max}} = 2$) | 32 Gaussian RBF, 5.0 Å cutoff | Movable-atom pooling + 101-pt softplus |

# S3. Training Protocols, Loss Functions, Evaluation Metrics, and Timing Benchmark

## S3.1 Group-holdout evaluation protocols

Generalization across unseen lattice temperatures and channel lengths is evaluated using separate whole-condition group-holdout protocols summarized in Table S5. For configuration generation, all nine temperatures of device L4 and all five devices at $T_{\mathrm{l}} = 300$ K are withheld as whole groups, yielding 13 identical zero-leakage held-out test conditions (6,500 configurations) for every generative model, while the remaining 32 conditions are used for training and validation checkpoint selection. For spectral prediction in main-text Fig. 4, each of the five held-out conditions, namely (L3, 300 K), (L4, 300 K), (L5, 300 K), (L3, 600 K), and (L3, 900 K), is evaluated in a dedicated fold where the entire target temperature row and target length column are withheld from training and validation (leaving 28 training conditions, 4 validation conditions, 1 test intersection condition, and 12 excluded axis conditions), repeated across four paired random seeds (41207, 89311, 73129, and 104729). Device L4 at 300 K belongs to the held-out set under both protocols and serves as the testbed for 50,000-configuration NM–BA cascade screening.

**Table S5.** Train, validation, and test partitions for configuration generation and two-way group-holdout spectral prediction.

| Protocol / Test condition | Train set | Validation conditions | Test set | Excluded |
| --- | --- | --- | --- | --- |
| Config. generation | 28 conds (14,000) | L5/200, L1/600, L2/900, L3/1000 (2,000) | 13 conds (6,500) | 0 |
| Pred. fold L3 / 300 K | 28 conds (14,000) | L1/200, L2/500, L5/800, L4/1100 (2,000) | L3 / 300 K (500) | 12 (6,000) |
| Pred. fold L4 / 300 K | 28 conds (14,000) | L1/200, L2/500, L3/800, L5/1100 (2,000) | L4 / 300 K (500) | 12 (6,000) |
| Pred. fold L5 / 300 K | 28 conds (14,000) | L1/200, L2/500, L3/800, L4/1100 (2,000) | L5 / 300 K (500) | 12 (6,000) |
| Pred. fold L3 / 600 K | 28 conds (14,000) | L1/200, L2/500, L5/800, L4/1100 (2,000) | L3 / 600 K (500) | 12 (6,000) |
| Pred. fold L3 / 900 K | 28 conds (14,000) | L1/200, L2/500, L5/800, L4/1100 (2,000) | L3 / 900 K (500) | 12 (6,000) |

## S3.2 Staged training objectives and optimization settings

**Stage 1 (independent pretraining).** NM-Flow is pretrained on MD-derived modal targets obtained by ridge projection onto the 24-mode basis ($c^* = m_{\mathrm{K}} \odot (\Phi^{\mathsf{T}}\Phi + 10^{-4}I)^{-1}\Phi^{\mathsf{T}}\Delta r$), minimizing a weighted sum of conditional coefficient flow-matching loss $L_{\mathrm{FM}}$, Gaussian scale-fitting loss $L_{\mathrm{scale}}$, envelope-moment loss $L_{\mathrm{env}}$ (mean, standard deviation, normalized axial profile, and 90th/95th percentiles over 32 thermal draws per structure), directional balance $L_{\mathrm{axis}}$, center-to-edge ratio $L_{\mathrm{CE}}$, and axial smoothness $L_{\mathrm{beam}}$,

$$L_{\mathrm{NM}} = L_{\mathrm{FM}} + 0.5L_{\mathrm{scale}} + L_{\mathrm{env}} + L_{\mathrm{axis}} + 5L_{\mathrm{CE}} + 0.2L_{\mathrm{beam}}. \tag{S9}$$

All spectral predictors in main-text Fig. 4 optimize a standardized Huber objective combining full-spectrum accuracy ($L_{\mathrm{s}}$), Fermi-level accuracy and distribution matching ($L_{\mathrm{G}}$), centered within-condition spectral fluctuation matching ($L_{\mathrm{f}}$), and pairwise ranking ($L_{\mathrm{r}}$),

$$L_{\mathrm{s}} = \langle H_{0.3}(e)\rangle + 0.35\langle|\bar{e}|\rangle + 0.30\langle|\Delta P - \Delta Y|\rangle, \quad s_j = \max(\mathrm{SD}_1(Y_{\cdot j}), 0.003), \quad e_{ij} = (P_{ij} - Y_{ij}) / s_j, \tag{S10}$$

$$L_{\mathrm{G}} = 0.40\langle H_{0.6}[(p - t)/a]\rangle + 0.15\langle H_{0.5}[(p - \bar{p} - t + \bar{t})/a]\rangle + 0.32W_1(p, t) / a, \tag{S11}$$

$$L_{\mathrm{spec}} = L_{\mathrm{s}} + L_{\mathrm{G}} + 0.50\langle H_{0.3}[(P_{ij} - \bar{P}_j - Y_{ij} + \bar{Y}_j)/s_j]\rangle + 0.25\langle \mathrm{softplus}[-\mathrm{sgn}(t_i - t_k)(p_i - p_k)/a]\rangle_{i<k}, \tag{S12}$$

where $H_\beta$ denotes the Huber loss, $P$ and $Y$ are predicted and MD–NEGF transmission spectra, $p$ and $t$ denote their Fermi-level values, $a = \max(\mathrm{SD}_0(t), 0.0012)$, and $\Delta$ denotes first differences along the energy axis. Checkpoints are selected by minimizing the equal-condition validation composite $V_c = [\mathrm{MAE}(P, Y) + 0.6\ \mathrm{MAE}(\bar{P}, \bar{Y})] / \max(\text{mean } \mathrm{SD}_0(Y), 0.01) + [0.65\ \mathrm{MAE}(p, t) + 0.70\ W_1(p, t)] / \max(\mathrm{SD}_0(t), 0.0012)$.

**Stage 2 (predictor adaptation with generator fixed).** With the pretrained generator held fixed, the predictor is adapted using paired MD spectral supervision $D(P, Y)$ combined with ensemble distribution losses matching the mean $\mu_{\mathrm{Z}}$, standard deviation $\sigma_{\mathrm{Z}}$, quantiles $Q_{\mathrm{Z}} = (Q_{0.10}, Q_{0.50}, Q_{0.90})$, and energy gradient $\Delta\mu_{\mathrm{Z}}$ of spectra predicted on generated configurations ($Z$) to MD–NEGF targets ($Y$) at the same device and temperature,

$$L_2 = D(P, Y) + D(\mu_Z, \mu_Y) + 2D(\sigma_Z, \sigma_Y) + D(Q_Z, Q_Y) + 0.1D(\Delta\mu_Z, \Delta\mu_Y), \tag{S13}$$

where $D(A, B) = \text{mean } H_{0.02}(A - B)$.

**Stage 3 (restricted joint refinement).** In the final refinement stage, the predictor and selected generator amplitude and calibration parameters are updated jointly while keeping the mean-arch and coefficient-flow networks strictly frozen. Retaining MD-configuration spectral and structural supervision preserves physical structural fidelity during joint updates,

$$L_3 = L_2 + 0.10\ L_{\text{NM}}, \tag{S14}$$

with checkpoints selected on the validation set using the combined paired and ensemble validation score $J_{\text{val}} = \text{MAE}(P, Y) + \text{MAE}(\mu_Z, \mu_Y) + 2\ \text{MAE}(\sigma_Z, \sigma_Y) + \text{MAE}(Q_Z, Q_Y)$. Optimization hyperparameters across all training stages and baseline benchmarks are listed in Table S6, where all four Fig. 4 spectral predictors share identical paired random seeds and FP32 precision, and Stage 1 BA in the NM–BA cascade uses piecewise learning rates of $1.2 \times 10^{-3}$ (epochs 1–3), $5.5 \times 10^{-4}$ (4–8), $2.3 \times 10^{-4}$ (9–24), $1.1 \times 10^{-4}$ (25–44), and $5.0 \times 10^{-5}$ (45–72).

**Table S6.** Optimization hyperparameters, learning-rate schedules, batch sizes, and epoch budgets across training stages and model benchmarks.

| Stage / Model | Optimizer & LR schedule | Weight decay / clip | Batch size | Epochs |
| --- | --- | --- | --- | --- |
| Stage 1 NM-Flow | AdamW, $2 \times 10^{-3}$, cosine decay to 0 | $10^{-5}$ / 1.0 | 64 | 70 |
| Stage 1 BA (NM–BA) | AdamW, piecewise 1.2e−3 → 5e−5 | $3 \times 10^{-4}$ / 2.0 | 64 | 72 |
| Stage 2 adaptation | AdamW, $1 \times 10^{-5}$, cosine decay to 0 | $10^{-5}$ / 2.0 | 20 | 24 |
| Stage 3 joint refinement | AdamW, $5 \times 10^{-6}$ (BA) / $1 \times 10^{-6}$ (gen) | $10^{-5}$ / 2.0 | 20 | 4 |
| Fig. 4 predictors (4 models) | AdamW, 1.2e−3 (1–3), 5.5e−4 (4–8), 2.3e−4 (9–16) | $3 \times 10^{-4}$ / 2.0 | 64 | 16 |
| HR baseline (2-stage) | AdamW, $2 \times 10^{-4}$, cosine decay to 0 | $10^{-5}$ / 1.0 | 64 | 120 |
| DDPM baseline | AdamW, $2 \times 10^{-4}$, cosine decay to 0 | $10^{-5}$ / 1.0 | 64 | 120 |
| Boltzmann generator | AdamW, $5 \times 10^{-4}$, cosine decay to $10^{-4}$ | $10^{-5}$ / 8.0 | 256 | 64 |

## S3.3 Mathematical definitions of evaluation metrics

For two equal-size empirical scalar ensembles $X$ and $Y$ of size $n$, the one-Wasserstein distance is $W_1(X, Y) = n^{-1} \sum_{j=1}^{n} |X_{(j)} - Y_{(j)}|$, where parentheses denote ascending order statistics. For each held-out condition $c$ (500 MD and 500 generated configurations indexed by $f$), movable atoms are partitioned into 16 axial bins $b_i = \min(\lfloor 16q_i \rfloor, 15)$, and the displacement Wasserstein error averages $W_1$ over all non-empty bins $B_c$. The carbon–carbon (C–C) bond-length Wasserstein error evaluates $W_1$ over the pooled distribution of all unique covalent bonds $E = \{(i, j) \mid i < j, m_i + m_j > 0, 1.35 < \|r_{ij}^0\| < 1.50\ \text{Å}\}$ under periodic minimum-image convention along $y$ (62 bonds per configuration in L4, yielding 31,000 bond lengths per 500-snapshot ensemble),

$$D_c = |B_c|^{-1} \sum_{b \in B_c} W_1(\{\|\Delta r_{fi}\|_2\}_{b_i=b}^{\text{MD}}, \{\|\Delta r_{fi}\|_2\}_{b_i=b}^{\text{gen}}), \quad C_c = W_1(\{\ell_{fb}\}^{\text{MD}}, \{\ell_{fb}\}^{\text{gen}}). \tag{S15}$$

For spectral prediction on 500 paired test configurations across 101 energy points, full-spectrum MAE averages $|P_{ij} - Y_{ij}|$ over all 50,500 entries, and spectral fluctuation concordance quantifies agreement of configuration-specific deviations centered around each energy's ensemble mean ($P'_{ij} = P_{ij} - \bar{P}_j$, $Y'_{ij} = Y_{ij} - \bar{Y}_j$),

$$\text{MAE} = (500 \times 101)^{-1} \sum_{i,j} |P_{ij} - Y_{ij}|, \quad C_{\text{fluct}} = [2 \sum_{i,j} P'_{ij} Y'_{ij}] / [\sum_{i,j} (P'_{ij})^2 + \sum_{i,j} (Y'_{ij})^2]. \tag{S16}$$

Relative spectral accuracy is quantified by mean absolute percentage error $\text{MAPE} = (100\% / n) \sum |P - Y| / |Y|$ and weighted absolute percentage error $\text{WAPE} = 100\% (\sum |P - Y|) / (\sum |Y|)$. For each L4 configuration in the large-ensemble screening analysis, within-structure C–C strain spread $s_\varepsilon$ (%) and per-bond length standard deviation SD (Å) are computed over all $|E| = 62$ covalent bonds using population standard deviation,

$$\varepsilon_b = 100(\ell_b / \ell_b^0 - 1), \quad s_\varepsilon = [|E|^{-1} \sum_{b \in E} (\varepsilon_b - \bar{\varepsilon})^2]^{1/2}, \quad \text{SD} = [|E|^{-1} \sum_{b \in E} (\ell_b - \bar{\ell})^2]^{1/2}. \tag{S17}$$

### S3.4 Computing environments and sampling-time benchmark protocol

All machine-learning models were implemented in Python with PyTorch, PyTorch Geometric, NumPy, and SciPy using GPU acceleration via CUDA. Generator training, cascade refinement, and sampling-time benchmarks were performed on a Linux workstation equipped with an Intel Xeon CPU and an NVIDIA GeForce RTX 4090 GPU. Multi-seed cross-architecture spectral prediction benchmarks were executed on NVIDIA A800 GPU compute nodes in single-precision (FP32) arithmetic.

Post-training configuration sampling speed in main-text Fig. 3(d) was benchmarked on held-out device L4 at 1000 K (48 total atoms, 40 movable atoms, 1,440 directed edges) on a single RTX 4090 GPU. Each ensemble size $N \in \{1, 5, 50, 500, 1{,}000\}$ was partitioned into sub-batches of at most 64 structures, preceded by one warmup pass per distinct sub-batch size. Five timed repetitions were executed in evaluation mode (with gradient tracking disabled) and explicit CUDA synchronization before and after wall-clock timing, capturing CPU batch assembly, host-to-device data copy, neural sampling, coordinate reconstruction, and device-to-host data copy. One-time upfront costs—generating the 32-condition training and validation MD trajectories ($8.3 \times 10^5$ s across 16,000 configurations under 36-process MPI, Table S2), model training, model loading, warmup, and disk I/O—are excluded from per-ensemble sampling times and amortized across unseen conditions and large-ensemble draws. Because neural sampling processes configurations independently in fixed 64-structure sub-batches with constant peak memory and no cross-batch coupling, wall-clock cost scales strictly linearly with batch count for $N > 1{,}000$, and runtimes at $10^4$–$10^6$ configurations are scaled linearly from the measured $N = 1{,}000$ mean. Classical MD times in Table S7 are anchored at the 500-configuration 1000 K L4 benchmark (26,685.8 s on 36 MPI processes, or 53.37 s/config) and scaled linearly across ensemble sizes (plotted up to 500 configurations in main-text Fig. 3d). Complete measured means, sample standard deviations, and scaled runtimes are reported in Table S7.

**Table S7.** Post-training wall-clock configuration sampling times (s) for device L4 at 1000 K on a single RTX 4090 GPU (means ± sample SD over five runs for $N \leq 1{,}000$ and linear batch scaling for $N \geq 10^4$) compared with classical MD.

| Ensemble $N$ | Basis | MD (est.) | NM-Flow | HR | DDPM | Boltzmann |
| ---: | :--- | ---: | ---: | ---: | ---: | ---: |
| 1 | Measured | 53.37 | 0.00327 ± 0.00007 | 0.02158 ± 0.00089 | 0.09767 ± 0.00182 | 0.00145 ± 0.00014 |
| 5 | Measured | 266.9 | 0.00374 ± 0.00013 | 0.02671 ± 0.00380 | 0.09869 ± 0.00103 | 0.00146 ± 0.00007 |
| 50 | Measured | 2,669 | 0.00755 ± 0.00007 | 0.07645 ± 0.00047 | 0.35156 ± 0.00023 | 0.00177 ± 0.00004 |
| 500 | Measured | 26,686 | 0.06359 ± 0.00090 | 0.76167 ± 0.00054 | 3.50557 ± 0.00502 | 0.01163 ± 0.00008 |
| 1,000 | Measured | 53,372 | 0.12554 ± 0.00086 | 1.52077 ± 0.00070 | 7.02202 ± 0.00749 | 0.02245 ± 0.00066 |
| $10^4$ | Scaled | $5.337 \times 10^5$ | 1.255 | 15.21 | 70.22 | 0.2245 |
| $10^5$ | Scaled | $5.337 \times 10^6$ | 12.55 | 152.1 | 702.2 | 2.245 |
| $10^6$ | Scaled | $5.337 \times 10^7$ | 125.5 | 1,521 | 7,022 | 22.45 |

# S4. Extended Benchmark Breakdowns and Ablation Studies

## S4.1 Per-condition configuration generation benchmarks across 13 held-out conditions

Figure S2 breaks down the atomic displacement and C–C bond-length one-Wasserstein distances underlying main-text Fig. 3(c) across all 13 held-out conditions, separated into the temperature sweep on unseen device L4 (200–1100 K) and the channel-length sweep at unseen $T_l$ = 300 K (L1–L5). NM-Flow achieves the lowest displacement $W_1$ in every held-out condition (0.04–0.11 Å, equal-condition mean 0.08 ± 0.02 Å versus 0.21 Å for DDPM, 0.25 Å for the Boltzmann generator, and 0.49 Å for HR) and the lowest C–C bond-length $W_1$ in every condition (0.001–0.008 Å, equal-condition mean 0.004 ± 0.002 Å versus 0.008 Å for the Boltzmann generator, 0.013 Å for HR, and 0.017 Å for DDPM). Across the L4 temperature sweep, HR bond-length error grows steadily with heating while DDPM degrades covalent bond statistics across all lengths, whereas NM-Flow remains flat and well-controlled at both scales.

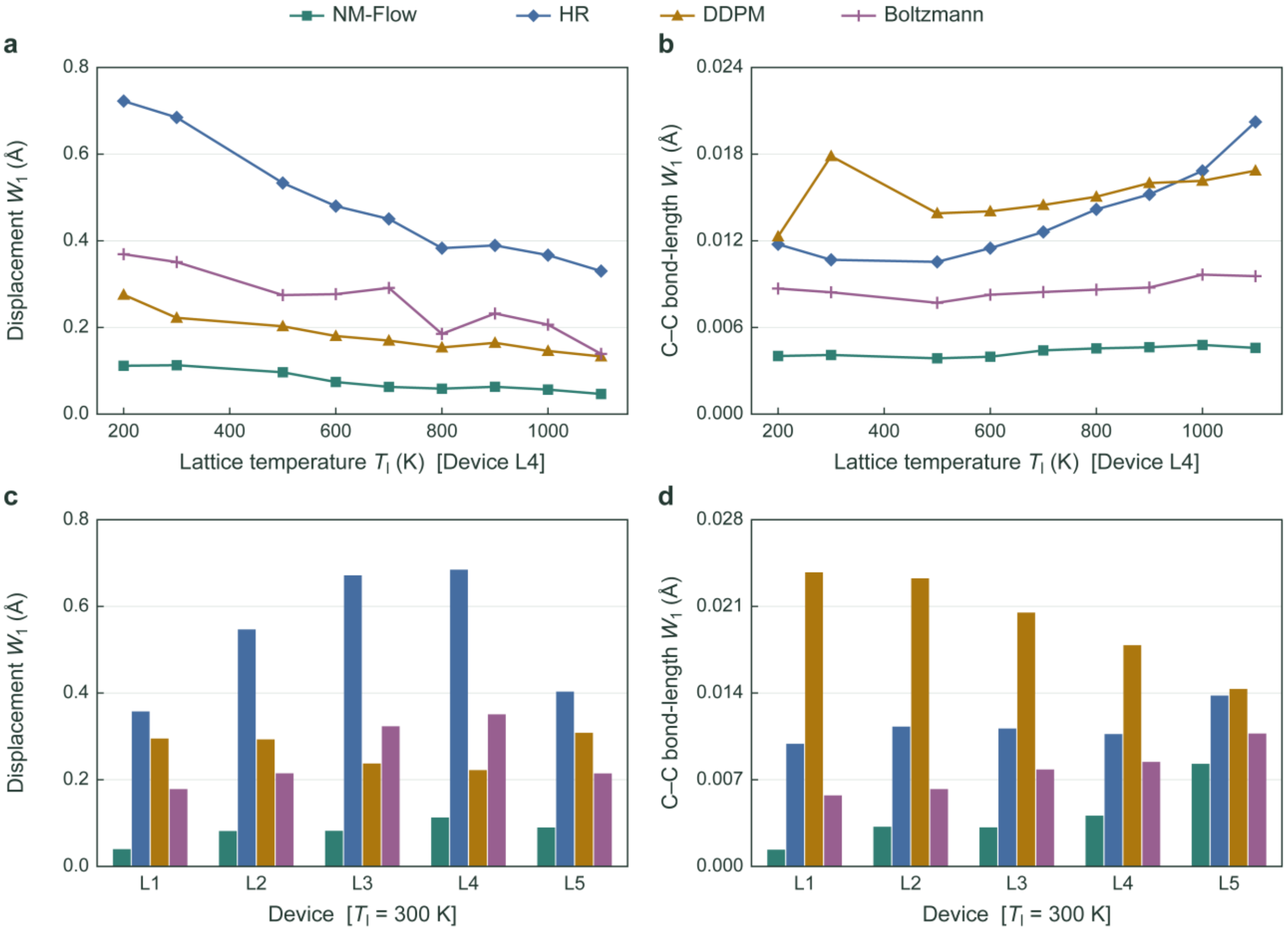

**Figure S2.** Per-condition configuration generation $W_1$ errors across all 13 held-out conditions (500 MD versus 500 generated configurations per condition). (a,b) Atomic displacement $W_1$ and C–C bond-length $W_1$ as functions of lattice temperature $T_l$ (200–1100 K) for unseen device L4. (c,d) Atomic displacement $W_1$ and C–C bond-length $W_1$ across devices L1–L5 at unseen $T_l$ = 300 K.

## S4.2 Per-condition spectral prediction benchmarks and relative errors

Figure S3 details the four-seed mean full-spectrum MAE, spectral fluctuation concordance, and BA relative percentage errors across the five held-out conditions shown in main-text Fig. 4(b). BA matches EquiformerV2 and SchNet in five-fold mean full-spectrum MAE (0.0381 versus 0.0383 and 0.0388) with the narrowest cross-condition spread (SD 0.0071) and achieves the lowest MAE on the extrapolated longest device L5 at 300 K (0.0458 versus 0.0504 for EquiformerV2, 0.0530 for MACE, and 0.0540 for SchNet). In spectral fluctuation concordance, BA outperforms every competing baseline in all five folds (0.253–0.368, mean 0.3222 versus 0.1995 for SchNet, 0.1943 for EquiformerV2, and 0.1036 for MACE). Across all five held-out folds, BA maintains relative errors well below 10%, attaining a five-fold mean full-spectrum MAPE of 6.47% (range 4.98%–8.14%), a full-spectrum WAPE of 5.45% (4.08%–7.11%), and a Fermi-level conductance MAPE of 5.24% (3.34%–8.02%).

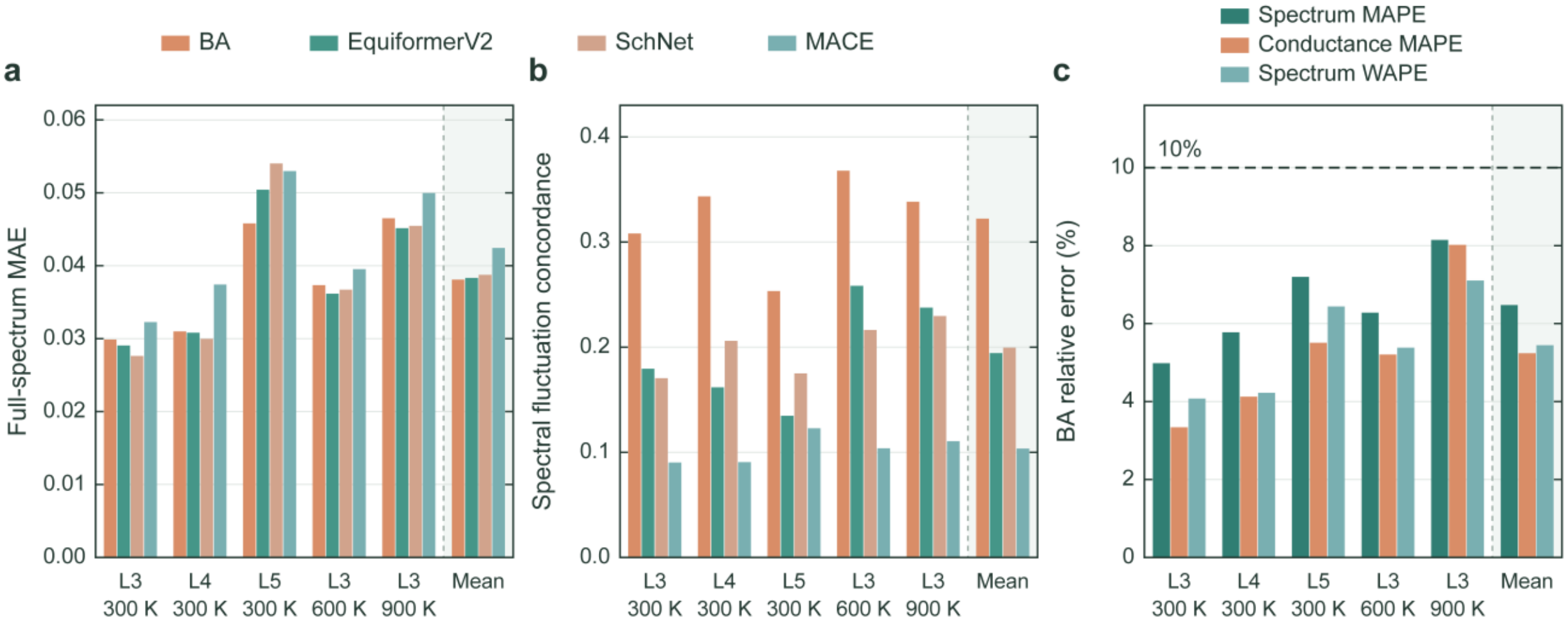

**Figure S3.** Per-condition spectral prediction performance across the five held-out folds and their equal-condition means (four paired random seeds per fold). (a) Full-spectrum MAE for BA, EquiformerV2, SchNet, and MACE. (b) Spectral fluctuation concordance $C_{\text{fluct}}$. (c) Relative percentage errors of BA (full-spectrum MAPE, Fermi-level conductance MAPE, and full-spectrum WAPE) compared with the 10% dashed reference line.

## S4.3 Ablation studies on 0 K conditioning and displacement-gated anchoring

Figure S4 isolates the contributions of the boundary–axial architecture, 0 K reference conditioning, and exact displacement-gated anchoring under matched four-seed training protocols. Even when target $T_0$ conditioning and output anchoring are removed (BA without $T_0$), BA still attains a five-fold mean spectral fluctuation concordance of 0.2839 (and 0.2175 on L5 at 300 K) at an unchanged full-spectrum MAE of 0.0381, exceeding SchNet (0.1995) by 42.3% and EquiformerV2 (0.1943) by 46.1% (Figure S4a). This margin confirms that the ordered axial and electrode attention pathway drives the core improvement in resolving configuration-to-configuration transport fluctuations independent of 0 K reference conditioning. Adding $T_0$ conditioning together with exact displacement-gated anchoring raises five-fold fluctuation concordance further to 0.3222 and lowers L5 conductance MAE by 37.2% from 0.00394 to 0.00248, whereas supplying $T_0$ solely as an unanchored input degrades L5 conductance MAE to 0.00975 (Figure S4b).

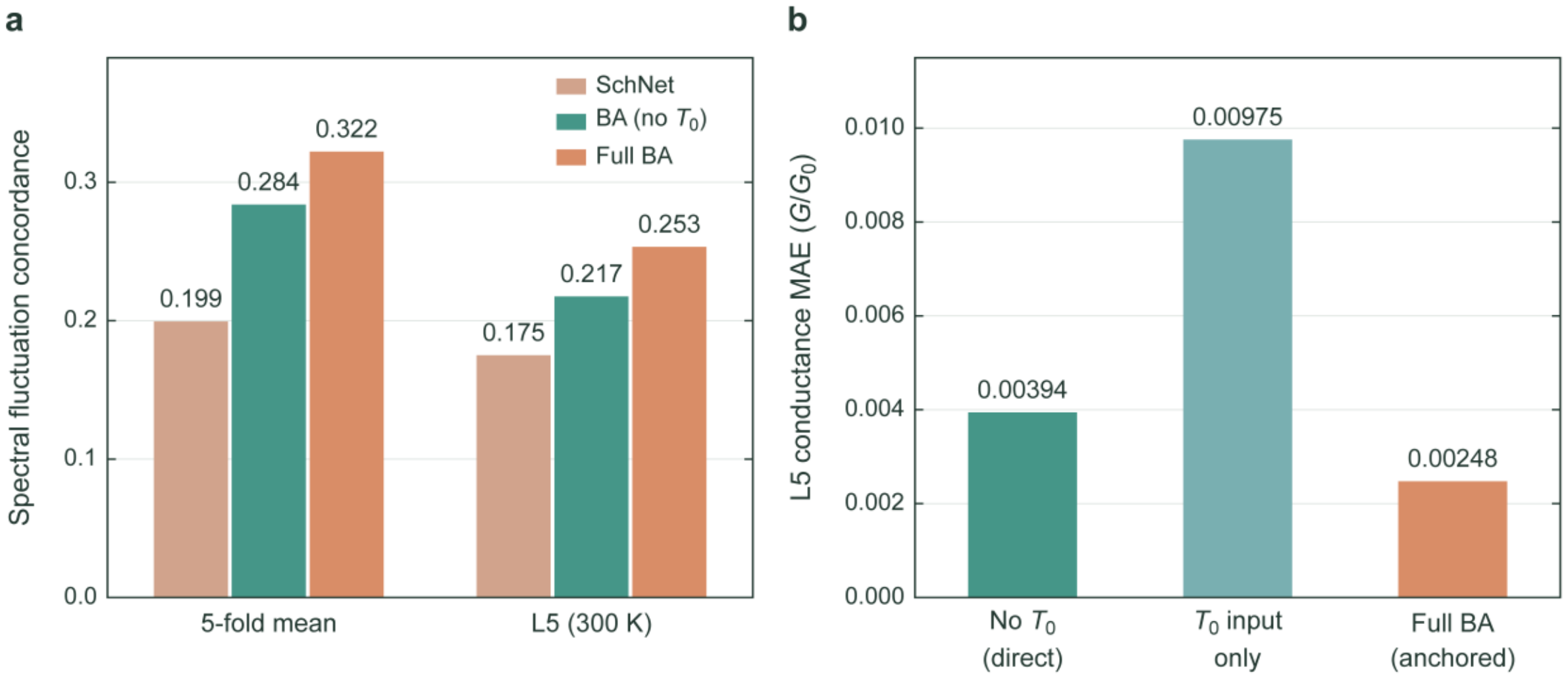

**Figure S4.** Paired four-seed ablation studies of the BA predictor. (a) Spectral fluctuation concordance across the five-fold held-out mean and L5 at 300 K comparing SchNet, BA without $T_0$ conditioning, and full anchored BA. (b) Effect of 0 K reference conditioning and exact displacement-gated anchoring on L5/300 K conductance MAE.

# S5. Large-Ensemble Screening Details and DFT–NEGF Tail Verification

## S5.1 Conductance distribution statistics and ensemble correlation

Large-ensemble screening was performed on held-out device L4 at $T_l$ = 300 K across 50,000 generated configurations from the coupled NM–BA cascade. Both the 500-snapshot MD–NEGF reference and the 50,000-configuration NM–BA ensemble share the identical modal histogram bin centered at $G/G_0 = 0.0568$ (bin width 0.00205 starting at 0.033175, containing 45.4% of MD snapshots and 37.5% of generated configurations) with an 84.1% histogram overlap. Four independent 500-configuration draws (labeled 500-draw groups 1–4 in main-text Fig. 5a) evaluated on the same histogram bins show peak-bin occupancies from 36.4% to 43.0% and overlaps of 83.4%–89.8% with MD–NEGF, demonstrating that minor peak-height offsets lie within 500-sample statistical scatter. Across the 50,000 generated configurations, 246 structures fall below the 500-snapshot MD minimum (0.0453) and 248 edge above the MD maximum (0.0591). Within-structure C–C strain spread spans 1.28%–2.36% in the 500 MD snapshots and 1.05%–4.08% in the 50,000 generated configurations, showing consistent inverse Spearman rank correlation with conductance ($\rho = -0.279$, $p = 2.3 \times 10^{-10}$ in MD–NEGF and $\rho = -0.302$ in NM–BA). Distribution summary statistics across the reference, full generated ensemble, and four 500-draw groups are compiled in Table S8.

**Table S8.** Conductance $G/G_0$ distribution quantiles, bounds, and Spearman rank correlation $\rho$ with within-structure C–C strain spread for held-out device L4 at 300 K.

| Ensemble | $n$ | Min | 5th pct. | Median | Max | Spearman $\rho$ |
| --- | ---: | ---: | ---: | ---: | ---: | ---: |
| MD–NEGF reference | 500 | 0.04533 | 0.05184 | 0.05662 | 0.05910 | −0.279 |
| NM–BA (50k) | 50,000 | 0.03636 | 0.05015 | 0.05573 | 0.06018 | −0.302 |
| 500-draw group 1 | 500 | 0.04287 | 0.04956 | 0.05600 | 0.05959 | −0.359 |
| 500-draw group 2 | 500 | 0.04419 | 0.05021 | 0.05592 | 0.05938 | −0.270 |
| 500-draw group 3 | 500 | 0.04385 | 0.05094 | 0.05570 | 0.05946 | −0.311 |
| 500-draw group 4 | 500 | 0.03997 | 0.05085 | 0.05584 | 0.05954 | −0.253 |

## S5.2 Full DFT–NEGF verification of tail candidates

Sixteen tail candidates randomly selected from the lowest 1% conductance regime (LC1–LC8, predicted $G/G_0 \leq 0.04682$) and highest 1% conductance regime (HC1–HC8, predicted $G/G_0 \geq 0.05889$) of the 50,000-configuration NM–BA ensemble for device L4 at 300 K were evaluated directly by independent first-principles DFT–NEGF calculations using the same electronic-structure settings as the reference dataset (PBE functional, PseudoDojo pseudopotentials, Medium NAO basis, 55 Hartree cutoff, $1 \times 7 \times 51$ electrode grid, and 300 transverse $k$ points). Complete per-candidate verification results and structural bond-strain metrics (including highlighted subsets HC1–HC3 and LC1–LC3 shown in main-text Fig. 5c,d) are listed in Table S9. All eight high-tail candidates exceed the MD 95th percentile (0.05837) and five (HC2, HC3, HC4, HC5, and HC7) exceed the unrounded MD maximum (0.05910) up to 0.06002 (median 0.05917, NM–BA MAE 0.00050). All eight low-tail candidates fall below the MD 5th percentile (0.05184) and three fall below the unrounded MD minimum (0.04533), namely LC6 (0.03814), LC7 (0.03943), and LC1 (0.04457) (median 0.04615, NM–BA MAE 0.00346). Verified low-conductance structures exhibit systematically higher within-structure C–C strain spread (mean 2.25% versus 1.58% for HC1–HC8, with 1.96%–2.26% for LC1–LC3 versus 1.43%–1.64% for HC1–HC3) and larger per-bond length standard deviations (0.028–0.037 Å versus 0.019–0.026 Å).

**Table S9.** Complete first-principles DFT–NEGF verification and structural bond-strain metrics for all 16 tail candidates (LC1–LC8 and HC1–HC8) from the 50,000-configuration NM–BA ensemble for device L4 at 300 K.

| Candidate | NM–BA $G/G_0$ | DFT–NEGF $G/G_0$ | Abs. error | Strain spread (%) | Bond SD (Å) | Comparison vs. MD |
| --- | ---: | ---: | ---: | ---: | ---: | --- |
| LC1 | 0.04526 | 0.04457 | 0.00069 | 1.96 | 0.028 | Below MD min |
| LC2 | 0.03737 | 0.04587 | 0.00850 | 2.26 | 0.032 | Within MD range |

| **Candidate** | **NM–BA $G/G_0$** | **DFT–NEGF $G/G_0$** | **Abs. error** | **Strain spread (%)** | **Bond SD (Å)** | **Comparison vs. MD** |
| --- | ---: | ---: | ---: | ---: | ---: | --- |
| LC3 | 0.04445 | 0.04792 | 0.00348 | 2.26 | 0.032 | Within MD range |
| LC4 | 0.04420 | 0.04930 | 0.00511 | 2.04 | 0.029 | Within MD range |
| LC5 | 0.04627 | 0.04644 | 0.00017 | 2.31 | 0.033 | Within MD range |
| LC6 | 0.03668 | 0.03814 | 0.00145 | 2.61 | 0.037 | Below MD min |
| LC7 | 0.03636 | 0.03943 | 0.00307 | 2.38 | 0.034 | Below MD min |
| LC8 | 0.04605 | 0.05129 | 0.00524 | 2.20 | 0.031 | Within MD range |
| HC1 | 0.05913 | 0.05872 | 0.00042 | 1.46 | 0.021 | Within MD range |
| HC2 | 0.06013 | 0.05968 | 0.00045 | 1.43 | 0.020 | Above MD max |
| HC3 | 0.05915 | 0.06002 | 0.00086 | 1.64 | 0.023 | Above MD max |
| HC4 | 0.05926 | 0.05913 | 0.00013 | 1.80 | 0.026 | Above MD max |
| HC5 | 0.05890 | 0.05929 | 0.00039 | 1.60 | 0.023 | Above MD max |
| HC6 | 0.05945 | 0.05869 | 0.00076 | 1.50 | 0.021 | Within MD range |
| HC7 | 0.06018 | 0.05921 | 0.00097 | 1.33 | 0.019 | Above MD max |
| HC8 | 0.05906 | 0.05905 | 0.00001 | 1.85 | 0.026 | Within MD range |
| **LC1–LC8 summary** | **Med. 0.04432** | **Med. 0.04615** | **MAE 0.00346** | **Mean 2.25** | **Mean 0.032** | **3/8 below min** |
| **HC1–HC8 summary** | **Med. 0.05921** | **Med. 0.05917** | **MAE 0.00050** | **Mean 1.58** | **Mean 0.022** | **5/8 above max** |